\documentclass[letterpaper, 10 pt, journal, twoside]{ieeetran}
\IEEEoverridecommandlockouts % for the \thanks command
\usepackage{amsmath}
\usepackage{amsfonts}
\usepackage{amssymb}
\usepackage{mathrsfs} % for \mathsrc
\usepackage{amsthm}
\usepackage{dsfont}

\usepackage{xspace}
\usepackage{derivative}

\usepackage[l3]{csvsimple}

\usepackage[cmintegrals,cmbraces,varbb]{newtxmath} % Math font
\usepackage[cal=cm,bb=ams]{mathalpha} % Improve calligraphic and bb math
\renewcommand{\ttfamily}{\fontencoding{T1}\fontfamily{lmtt}\selectfont}

\newtheorem{theorem}{Theorem}
\newtheorem{lemma}{Lemma}

\newtheorem{corollary}{Corollary}
\newtheorem{proposition}{Proposition}

\newtheorem{assumption}{Assumption}

\usepackage{booktabs}
\usepackage{romannum}
\usepackage{multirow}

\usepackage{enumitem}

\usepackage{caption}
\usepackage{siunitx}
\usepackage[pdftex]{graphicx}

\makeatletter
\let\NAT@parse\undefined
\makeatother

\usepackage[hidelinks]{hyperref}
\usepackage[nameinlink,sort]{cleveref}

\crefname{appendix}{Appendix}{Appendices}
\AtBeginEnvironment{appendices}{\crefalias{section}{appendix}}
\crefname{assumption}{Assumption}{Assumptions}
\crefname{lemma}{Lemma}{Lemmas}
\crefname{theorem}{Theorem}{Theorems}
\crefname{section}{Section}{Sections}
\crefname{proposition}{Proposition}{Propositions}
\crefname{equation}{}{}
\crefmultiformat{equation}{(#2#1#3}{, #2#1#3)}{, #2#1#3}{, #2#1#3)}
\crefrangeformat{equation}{(#3#1#4-#5#2#6)}
\crefrangeformat{assumption}{Assumptions #3#1#4-#5#2#6}
\crefname{algorithm}{Algorithm}{Algorithms}
\crefname{subsection}{Section}{Sections}
\crefname{paragraph}{Paragraph}{Paragraph}
\crefname{figure}{Figure}{Figures}
\crefname{table}{Table}{Tables}

\usepackage{algorithm}
\usepackage{algpseudocode}
\algnewcommand\algorithmicinput{\textbf{Init:}}
\algnewcommand\Init{\item[\algorithmicinput]}

\usepackage{csquotes}
\usepackage[english]{babel}

\usepackage{tikz}
\usepackage{pgfplots}
\pgfplotsset{compat=newest}
\usepgfplotslibrary{groupplots}
\usepackage{hf-tikz}
\usetikzlibrary{tikzmark}
\usetikzlibrary{calc}
\usepackage{etoolbox}
\errorcontextlines\maxdimen
\newcommand{\ALGtikzmarkcolor}{black}% customise this, if you want
\newcommand{\ALGtikzmarkextraindent}{4pt}% customise this, if you want
\newcommand{\ALGtikzmarkverticaloffsetstart}{-.75ex}% customise this, if you want
\newcommand{\ALGtikzmarkverticaloffsetend}{-.5ex}% customise this, if you want
\makeatletter
\newcounter{ALG@tikzmark@tempcnta}
\newcommand\ALG@tikzmark@start{%
    \global\let\ALG@tikzmark@last\ALG@tikzmark@starttext%
    \expandafter\edef\csname ALG@tikzmark@\theALG@nested\endcsname{\theALG@tikzmark@tempcnta}%
    \tikzmark{ALG@tikzmark@start@\csname ALG@tikzmark@\theALG@nested\endcsname}%
    \addtocounter{ALG@tikzmark@tempcnta}{1}%
}
\def\ALG@tikzmark@starttext{start}
\newcommand\ALG@tikzmark@end{%
    \ifx\ALG@tikzmark@last\ALG@tikzmark@starttext
    \else
        \tikzmark{ALG@tikzmark@end@\csname ALG@tikzmark@\theALG@nested\endcsname}%
        \tikz[overlay,remember picture] \draw[\ALGtikzmarkcolor] let \p{S}=($(pic cs:ALG@tikzmark@start@\csname ALG@tikzmark@\theALG@nested\endcsname)+(\ALGtikzmarkextraindent,\ALGtikzmarkverticaloffsetstart)$), \p{E}=($(pic cs:ALG@tikzmark@end@\csname ALG@tikzmark@\theALG@nested\endcsname)+(\ALGtikzmarkextraindent,\ALGtikzmarkverticaloffsetend)$) in (\x{S},\y{S})--(\x{S},\y{E});%
    \fi
    \gdef\ALG@tikzmark@last{end}%
}
\apptocmd{\ALG@beginblock}{\ALG@tikzmark@start}{}{\errmessage{failed to patch}}
\pretocmd{\ALG@endblock}{\ALG@tikzmark@end}{}{\errmessage{failed to patch}}
\makeatother
\usepackage{pgfplotstable}

\pgfplotsset{
    discard if not/.style 2 args={
        x filter/.code={
            \edef\tempa{\thisrow{#1}}
            \edef\tempb{#2}
            \ifx\tempa\tempb
            \else
                \def\pgfmathresult{inf}
            \fi
        }
    }
}

\usepackage{balance}
\definecolor{red1}{HTML}{E3120B} % #E3120B
\definecolor{red2}{HTML}{CC100A} % #CC100A
\definecolor{red3}{HTML}{F6423C} % #F6423C
\definecolor{red4}{HTML}{FEE7E7} % #FEE7E7

\definecolor{backgroundred1}{HTML}{E1D0D0} % #E1D0D0
\definecolor{backgroundred2}{HTML}{EBE0E0} % #EBE0E0
\definecolor{backgroundred3}{HTML}{F5F0EF} % #F5F0EF

\definecolor{blue1}{HTML}{141F52} % #141F52
\definecolor{blue2}{HTML}{1F2E7A} % #1F2E7A
\definecolor{blue3}{HTML}{2E45B8} % #2E45B8
\definecolor{blue4}{HTML}{475ED1} % #475ED1
\definecolor{blue5}{HTML}{D6DBF5} % #D6DBF5
\definecolor{blue6}{HTML}{EBEDFA} % #EBEDFA

\definecolor{backgroundblue1}{HTML}{D0D3E1} % #D0D3E1
\definecolor{backgroundblue2}{HTML}{E0E2EB} % #E0E2EB
\definecolor{backgroundblue3}{HTML}{EFF0F5} % #EFF0F5

\definecolor{green1}{HTML}{4C9C16} % #4C9C16
\definecolor{green2}{HTML}{62C91D} % #62C91D
\definecolor{green3}{HTML}{7BE236} % #7BE236
\definecolor{green4}{HTML}{E2F9D2} % #E2F9D2
\definecolor{green5}{HTML}{F0FCE9} % #F0FCE9

\definecolor{yellow1}{HTML}{F9C31F} % #F9C31F
\definecolor{yellow2}{HTML}{FBD051} % #FBD051
\definecolor{yellow3}{HTML}{FCDE83} % #FCDE83
\definecolor{yellow4}{HTML}{FEF2CD} % #FEF2CD
\definecolor{yellow5}{HTML}{FEF8E6} % #FEF8E6

\definecolor{orange1}{HTML}{F97A1F} % #F97A1F
\definecolor{orange2}{HTML}{FB9851} % #FB9851
\definecolor{orange3}{HTML}{FCB583} % #FCB583
\definecolor{orange4}{HTML}{FEE1CD} % #FEE1CD
\definecolor{orange5}{HTML}{FEF0E6} % #FEF0E6

\definecolor{gray1}{HTML}{0D0D0D} % #0D0D0D
\definecolor{gray2}{HTML}{1A1A1A} % #1A1A1A
\definecolor{gray3}{HTML}{333333} % #333333
\definecolor{gray4}{HTML}{595959} % #595959
\definecolor{gray5}{HTML}{666666} % #666666
\definecolor{gray6}{HTML}{B3B3B3} % #B3B3B3
\definecolor{gray7}{HTML}{D9D9D9} % #D9D9D9
\definecolor{gray8}{HTML}{F2F2F2} % #F2F2F2
\definecolor{gray9}{HTML}{FFFFFF} % #FFFFFF

\colorlet{nominal_hull_color}{blue1}
\colorlet{nominal_hull_color_fill}{blue1}
\colorlet{adapted_hull_color}{red1}
\colorlet{adapted_hull_color_fill}{red1}
\colorlet{origin_color}{gray1}
\colorlet{x0_color}{gray1}
\colorlet{zero_error_value}{backgroundred3}
\colorlet{full_error_value}{red1}
\colorlet{zero_error_input}{backgroundblue3}
\colorlet{full_error_input}{blue1}
\colorlet{axis_left_color}{blue1}
\colorlet{axis_right_color}{orange1}

\pgfplotsset{
    axis line style = {color=gray1,semithick},
    tick style = {color=gray1,semithick},
    tick label style = {color=gray1},
    xlabel style = {color=gray1,font=\footnotesize},
    every axis y label/.append style = {color=gray1,font=\footnotesize},
    legend style = {
        draw=gray1,
        style={text=gray1},
        semithick,
        font=\footnotesize
    },
    grid style = {gray7},
    tick label style={font=\scriptsize},
    grid=both,
    legend cell align=left,
    title style = {font=\footnotesize},
    colorbar style={
        tick label style={font=\scriptsize},
        label style={font=\footnotesize},
    }
}

\pgfplotsset{solid/.style={thick}}
\pgfplotsset{dashed/.style={thick, dash pattern=on 5pt off 2pt}}
\pgfplotsset{dashdot/.style={thick, dash pattern=on 5.25pt off 1.75pt on 1.75pt off 1.75pt}}
\pgfplotsset{mark_square/.style={mark=square*, mark size=1pt}}
\pgfplotsset{mark_halfsquare/.style={mark=halfsquare*, mark size=1pt}}

\pgfplotsset{benchmark/.style={solid,ultra thick,gray6}}
\pgfplotsset{no_adapt/.style={solid,mark=square*,mark options={solid},mark size=1pt,blue1}}
\pgfplotsset{adapt/.style={solid,mark=*,mark options={solid},mark size=1.2pt,yellow1}}
\pgfplotsset{adapt_k/.style={solid,mark=square*,mark options={solid,rotate=45},mark size=1pt,red1}}
\pgfplotsset{no_adapt_success/.style={solid,ultra thick,blue1!30}}
\pgfplotsset{adapt_success/.style={solid,ultra thick,yellow1!30}}
\pgfplotsset{adapt_k_success/.style={solid,ultra thick,red1!30}}

\pgfplotsset{eh_elec/.style={solid,blue1}}
\pgfplotsset{eh_elec_nom/.style={dashed,blue4}}
\pgfplotsset{eh_gas/.style={solid,orange1}}
\pgfplotsset{eh_gas_nom/.style={dashed,orange3}}
\pgfplotsset{eh_heat/.style={solid,red1}}
\pgfplotsset{eh_pv/.style={solid,yellow1}}

\pgfplotsset{eh_demand/.style={solid,gray3}}
\pgfplotsset{eh_band/.style={draw=none,fill=blue5,area legend}}
\pgfplotsset{eh_not_adapted/.style={solid,blue1}}
\pgfplotsset{eh_adapted/.style={solid,red1}}
\pgfplotsset{eh_retrained/.style={dashed,green1}}
\pgfplotsset{eh_clairvoyant/.style={benchmark}}

\pgfplotsset{eh_months/.style={
    xmin=0, xmax=364,
    xtick={41,133,225,315},
    xticklabels={Jul,Oct,Jan,Apr},
    minor xtick={11,72,103,164,194,256,284,345},
}}

\newif\ifred
\redfalse

\newcommand{\R}{\ensuremath{\mathbb{R}}}
\newcommand{\N}{\ensuremath{\mathbb{N}}}

\ifred
\newcommand{\chg}[1]{\textcolor{red1}{#1}}
\newcommand{\chgo}[1]{\textcolor{orange1}{#1}}
\newcommand{\orangeon}{\color{orange1}}
\newcommand{\chgg}[1]{\textcolor{green1}{#1}}
\else
\newcommand{\chg}[1]{#1}
\newcommand{\chgo}[1]{#1}
\newcommand{\chgg}[1]{#1}
\newcommand{\orangeon}{}
\fi

\newcommand{\chgt}[1]{\texorpdfstring{\chgo{#1}}{#1}}

\usepackage{accents}

\newcommand\munderbar[1]{%
  \underaccent{\bar}{#1}}

\newif\ifcompile
\compilefalse
\newif\ifmainfile
\mainfiletrue
\newif\ifbio
\biofalse

\begin{document}

% ==========================================================================
%
\title{\bfseries Parameter-Adaptive Value Function Approximation using Differentiable MPC}
\author{
    Riccardo Zuliani, %
    Alberto de Luca, %
    Efe C. Balta, %
    and John Lygeros%
    \thanks{
        The work of Riccardo Zuliani is supported by the Swiss National Science Foundation %
        under NCCR Automation (grant agreement 51NF40\_180545). The authors are with %
        the Automatic Control Laboratory, ETH Zurich, 8092 Zurich, Switzerland. E. C. Balta is with %
        Inspire AG, 8092 Zurich, Switzerland \texttt{\small$\{$rzuliani,adeluc,lygeros$\}$@ethz.ch}, 
        \texttt{\small ebalta@inspire.ch}.
    }
}
\maketitle
%
% Abstract
\begin{abstract}
Model Predictive Control can be viewed as a finite-horizon, suboptimal approximation of an infinite-horizon optimization problem. 
A standard way to mitigate the resulting short-sighted behavior is to introduce a terminal cost that approximates the tail of cost-to-go beyond the prediction horizon, thereby capturing the infinite-horizon objective.
These value function approximations, however, are expensive to construct and must be recomputed whenever system parameters change. 
In this paper, we propose a \chgo{training-free} algorithm to efficiently adapt an existing value function approximation to parameter changes with a sensitivity-based first-order expansion. 
We provide rigorous guarantees for our method and \chgo{specialize it to two data-driven value function constructions, validating it in simulation}.
\end{abstract}
%
% ==========================================================================
% MAIN BODY
% ==========================================================================
%
% 1. INTRODUCTION
\section{Introduction}
Model predictive control (MPC) is an established control technique, widely adopted for its flexibility, performance, and applicability.
Due to the finite prediction horizon, MPC is inherently suboptimal, with performance deteriorating as the horizon decreases.
A common approach is to augment the finite-horizon cost with a terminal cost that approximates the tail of the infinite-horizon cost-to-go, thereby recovering near-optimal performance without extending the horizon.

Constructing an accurate value function approximation in the presence of constraints is, however, a computationally demanding task, typically requiring extensive simulation or large amounts of data.
Moreover, value functions depend on system parameters, such as operating setpoint, system dynamics, or expected disturbance profile.
When these parameters change, the existing approximation loses accuracy, requiring an expensive recomputation.

\chgo{In this paper, we propose an algorithm to adapt the existing approximation to parameter changes instead of recomputing it.
Our work is based on the observation that most value function approximations are described by a finite set of parameter-dependent data, such as stored trajectories or cost-to-go values.
By computing the sensitivity of the data alongside the value function construction, we obtain a first-order correction that requires no training and comes with guarantees on the accuracy of the adapted MPC.}

\paragraph*{Related work}
\chg{The idea of introducing a terminal cost and constraint in linear-quadratic MPC formulations was pioneered by \cite{Sznaier1987}, where the LQR value function serves as the terminal cost approximation, and was subsequently extended and formalized in \cite{Mayne2000}, where the authors proved that a terminal cost satisfying a Lyapunov decrease condition, together with a positively invariant terminal constraint set, guarantees stability and recursive feasibility.
The approach was extended to nonlinear systems in \cite{Chen1998}, where the terminal cost is computed on the linearized dynamics around the equilibrium point and it is guaranteed to upper-bound the infinite-horizon cost-to-go.
The terminal constraint can be removed if the terminal cost is scaled by a weighting factor, with a region of attraction growing with the magnitude of the rescaling, as shown in \cite{Limon2006}.
More recently, this framework has been extended to robust nonlinear MPC \cite{Kohler2021}.}
\chg{In \cite{Bemporad2002}, it was first observed that the optimal cost-to-go of a linear-quadratic MPC problem is a convex piecewise quadratic function of the initial condition, a structural result later exploited in \cite{He2024} to derive computationally efficient value function approximations.}

\chg{A parallel and increasingly influential thread concerns learning value function approximations directly from data or closed-loop trajectories.
One common strategy is to use supervised learning on artificial neural networks \cite{Teichrib2021} or input-convex neural networks \cite{Seel2022,Du2026}.}
\chgo{Extensions consider soft-constrained value functions that permit temporary loss of feasibility \cite{Chatzikiriakos2024}, or use the scenario approach to ensure, with high confidence, a cost descent condition on a large portion of the state space \cite{Baltussen2025}.}
\chg{The value function can also be learned through reinforcement learning, as in \cite{Bhardwaj2020}.}

\chgo{Alternatively, the value function can be constructed directly from stored trajectories.}
\chg{In \chgo{\cite{Rosolia2018}}, past system trajectories are used for constructing a value function that ensures a non-increasing closed-loop cost across iterations for nonlinear systems.
Every safe state visited in the past is included in the terminal constraint through a binary constraint, making this approach computationally challenging for large numbers of data-points.
The approach simplifies for linear systems \cite{Rosolia2017}, where one can consider the convex hull of the safe states and remove the integer variables.}
\chgo{In stochastic settings, \cite{Darivianakis2017} constructs a value function by interpolating the optimal cost-to-go of a set of linear programs, each solved for a different disturbance realization.}

\chgo{All these constructions assume fixed system parameters, and only a few works address their adaptation to parameter changes.}
\chg{In \cite{Abdufattokhov2021} the authors learn a parametric quadratic terminal value function by solving a regression problem\chgo{, so that the terminal cost can be adapted whenever the system parameters change}.}
\chgo{In \cite{Hose2024}, the solution map of an MPC controller and its sensitivity to parameter variations are approximated using two neural networks, enabling a fast first-order Taylor approximation of the control input whenever the parameter changes, and \cite{wang2025} uses a similar approach to adapt the terminal value function.
These methods, however, require an offline training phase over the parameter space and come with no guarantees.}

\chgo{Our method is based on differentiable optimization, which} \chg{broadly refers to those techniques that utilize the sensitivity of the solution map of optimization problems in their calculations.
This recent line of work was pioneered by \cite{Amos2017}, and later picked up by several papers in the context of MPC \cite{Amos2018,Agrawal2019,Gros2020,Zuliani2025}.
The topic of sensitivity analysis itself is much older \cite{Fiacco1990,Jittorntrum1984}.}

{\orangeon
\paragraph*{Contributions}
We consider MPC schemes in which the value function approximation acts as the terminal cost, possibly together with a terminal set.
Our contributions are as follows:
\begin{enumerate}[label=\textit{\roman*}.]
\item we propose a general adaptation framework, applicable to any terminal cost and set parameterized by a finite-dimensional vector $z(\theta)$;
\item we show that if the adapted data are accurate to order $\gamma$, the optimal value and the optimizers of the adapted MPC are accurate to order $\gamma$ and $\gamma/2$, respectively (to order $\gamma$ if the terminal set is fixed);
\item we specialize our framework to two data-driven constructions: the learning MPC of \cite{Rosolia2017}, and the stochastic value functions of \cite{Darivianakis2017}.
\end{enumerate}
We choose the two constructions in \textit{iii} because they are expensive to compute, requiring repeated closed-loop simulations or the solution of many linear programs, respectively, and recomputing them is precisely what our method avoids.
}

\paragraph*{Outline}
\chgo{The remainder of this paper is structured as follows: \cref{section:pf,section:pm} describe the problem formulation and our adaptation method for a generic parametric value function, respectively.
\cref{section:borr,section:env} specialize it to the learning MPC of \cite{Rosolia2017} and to the stochastic value functions of \cite{Darivianakis2017}, respectively, and \cref{section:num} validates both in simulation.}

\paragraph*{Notation}
For $a,b\in\mathbb{Z}$, $a \leq b$, let $[a,b]:=\{ c\in \mathbb{Z} : a \leq c \leq b \}$.
$\|\cdot\|$ is the Euclidean norm and $\mathbb{B}:=\{ x: \|x\| \leq 1 \}$.
For a sequence $\{ z_k \}_{k\in[0,N]}$, we use $[z_0\,\cdots\,z_N]$ and $(z_0,\dots,z_N)$ for horizontal and vertical concatenation, respectively.
For a function $V(x,y)$, we write $D_x V(x,y)[\delta x]$, $D_y V(x,y)[\delta y]$, and $D V(x,y)[\delta x, \delta y]$ for the partial and full directional derivatives in directions $\delta x$, $\delta y$, and $(\delta x, \delta y)$, respectively.
\chg{We use $[x]_+$ for any $x\in\R^n$ to denote the projection of $x$ onto the non-negative orthant.}

%
% --------------------------------------------------------------------------
%
% 2. PROBLEM FORMULATION
\section{Problem Formulation}\label{section:pf}
Consider the infinite-horizon optimal control problem
\begin{align} \label{eq:pf:infinite_horizon_ocp}
\begin{split}
\operatorname*{minimize}_{\{ x_t,u_t \}_{t\in\N}} & \quad \sum_{t=0}^{\infty} \ell_\theta(x_t,u_t) \\
\text{subject to} & \quad x_{t+1} = f_\theta(x_t,u_t),~ t\in\N, \\
& \quad x_t \in \mathcal{X}_\theta,~ u_t \in \mathcal{U}_\theta,~ t\in\N, \\
& \quad x_0 = \chgg{x_\text{init}},
\end{split}
\end{align}
where, for each $t\in\N$, $x_t\in\R^{n}$ and $u_t\in\R^{m}$ denote the state and the input of the system, respectively, and $\theta\in\Theta\subseteq\R^{p}$ is a known parameter encoding environmental factors such as modeling assumptions, system parameters, or cost specifications. 
To obtain a computationally tractable approximation of \cref{eq:pf:infinite_horizon_ocp}, we apply the receding-horizon control law
\begin{align}\label{eq:pf:closed_loop_dynamics}
x_{t+1} = f_\theta(x_t,u_t), \quad u_t = \pi(x_t), \quad t\in\N, \chgg{\quad x_0 = x_\text{init},}
\end{align}
where $\pi\chgg{(x_t)}$ is the first optimal control input of the problem
\begin{subequations}
\label{eq:pf:finite_horizon_ocp}\begin{align}
\operatorname*{minimize}_{\chgg{x_{\cdot|t},u_{\cdot|t}}} 
& \quad 
\chgg{\sum_{k=0}^{N-1} \ell_\theta(x_{k|t},u_{k|t}) + V_\theta(x_{N|t})} \\
\text{subject to} 
& \quad \chgg{x_{k+1|t} = f_\theta(x_{k|t},u_{k|t}),~ k\in[0,N\!-\!1]}, \label{eq:pf:finite_horizon_ocp:dyn} \\
& \quad \chgg{x_{k|t} \in \mathcal{X}_\theta,\; u_{k|t} \in \mathcal{U}_\theta,~ k\in[0,N\!-\!1]}, \label{eq:pf:finite_horizon_ocp:stage} \\
& \quad \chgg{x_{N|t}} \in \mathcal{X}_\theta^f,~ \chgg{x_{0|t} = x_t}.
\end{align}
\end{subequations}
\chgg{where $x_{k|t}$ and $u_{k|t}$ denote the state and input predicted $k$ steps ahead at time $t$, and $x_{\cdot|t}=(x_{0|t},\dots,x_{N|t})$, $u_{\cdot|t}=(u_{0|t},\dots,u_{N-1|t})$.}
The terminal cost $V_\theta:\R^{n}\to\R$ is chosen so that the receding-horizon control input $u_t$ closely approximates an optimal solution of \cref{eq:pf:infinite_horizon_ocp}, while the terminal set $\mathcal{X}_\theta^f \subseteq \mathcal{X}_\theta$ is designed to ensure recursive feasibility.
\chg{We require the following.
\begin{assumption}\label{ass:pf:smooth_problem}
There exists $h:\R^n\times\R^m\times\R^p\to\R^{n_h}$ for which $\mathcal{X}_\theta\times\mathcal{U}_\theta=\{(x,u):h_\theta(x,u)\leq 0\}$, and the set is compact for all $\theta$.
Moreover, the functions $f_\theta(x,u)$, $\ell_\theta(x,u)$, and $h_\theta(x,u)$ are continuously differentiable in $(x,u,\theta)$.
\end{assumption}}
Any change in the parameter $\theta$ requires updating all dependent terms in \cref{eq:pf:finite_horizon_ocp}. 
While this is a straightforward, low-cost operation for the dynamical constraints \cref{eq:pf:finite_horizon_ocp:dyn} and stage constraints \cref{eq:pf:finite_horizon_ocp:stage}, recomputing $V_\theta$ and $\mathcal{X}_\theta^f$ is computationally intensive and data-heavy. 
To address this, we propose a framework that approximates these terms for a perturbed parameter $\bar{\theta}=\theta+\delta\theta$, assuming $V_\theta$ and $\mathcal{X}_\theta^f$ are available. 
The approach leverages a Taylor expansion computed efficiently alongside the value function, allowing us to retrieve accurate approximations for unseen parameters with minimal computational overhead.

We assume that both components depend smoothly on a finite-dimensional set of variables $z(\theta) \in \R^{q}$, $z:\R^p\to\R^q$.
\chg{\begin{assumption}\label{def:pf:smooth_in_z}
The terminal ingredients are given by
\begin{subequations}
\label{eq:pf:terminal_ingredients_explicit}\begin{align}
V_\theta(x) &:= V(x; z(\theta)), \\
\mathcal{X}^f_\theta = \mathcal{X}^f(z(\theta)) &:= \{ x: g(x,z(\theta)) \leq 0 \}.
\end{align}
\end{subequations}
where $g:\R^n\times\R^q\to\R^{n_g}$ and $V:\R^n\times\R^q\to\R$ are twice continuously differentiable in $(x,z)$.
\end{assumption}}
Our method can be applied to any problem whose terminal ingredients admit a formulation like \cref{eq:pf:terminal_ingredients_explicit} and, importantly, work for any $z$ as long as some mild assumptions are verified.
\chgo{Our method is most useful when $z(\theta)$ is expensive to recompute, as is the case for the two data-driven constructions considered in \cref{section:borr,section:env}.}
\chg{In some cases, like the learning MPC in \cref{section:borr}, the terminal set is described with additional auxiliary variables alongside $x$.
This can be accommodated in our framework, with all theoretical results holding verbatim.}
%
% --------------------------------------------------------------------------
%
% 3. PROPOSED METHOD
\section{Proposed Method}\label{section:pm}
To characterize how the terminal ingredients vary with the model parameters, consider a nominal parameter $\theta$ and a perturbed parameter $\bar{\theta} := \theta + \delta \theta$. 
Let $\mathcal{X}_\theta^f$ and $\mathcal{X}_{\bar{\theta}}^f$ denote the corresponding terminal sets. 
Without loss of generality, the perturbed terminal set can be represented using \cref{eq:pf:terminal_ingredients_explicit} as
\begin{align} \label{eq:pm:set_displacement}
\mathcal{X}^f_{\bar{\theta}} = \mathcal{X}^f(z(\theta) + \delta z(\theta; \delta \theta )),
\end{align}
where $\delta z(\theta; \delta \theta) := z(\theta+\delta \theta)-z(\theta)$ is the displacement of the $z$ variable due to the parameter change $\delta \theta$.
For small $\delta\theta$, the displacement can be approximated using a first-order Taylor approximation $\delta z(\theta;\delta\theta) \approx D_\theta z(\theta)[\delta\theta]$.
We can therefore approximate $\mathcal{X}^f_{\bar{\theta}}$ and $V_{\bar{\theta}}$ via
\begin{subequations}
\label{eq:pm:terminal_approximated}\begin{align}
\widehat{\mathcal{X}}^f_{\bar{\theta}} & := \mathcal{X}^f(z(\theta) + D_\theta z(\theta)[\delta\theta]), \label{eq:pm:set_displacement_approximated} \\
\widehat{V}_{\bar{\theta}} (x) & := V(x; z(\theta) + D_\theta z(\theta)[\delta\theta]), \label{eq:pm:value_function_approximation}
\end{align}
\end{subequations}
The following assumption bounds the accuracy of the Taylor approximation on the adapted data.
\chg{\begin{assumption}\label{ass:pm:data_accuracy}
Given any $\theta\in\Theta$, there exist $\epsilon>0$, $\gamma>0$, and $L_z>0$ such that for all $\|\delta\theta\|\leq\epsilon$ the adapted data satisfy 
$$\|z(\theta)+D_\theta z(\theta)[\delta \theta]-z(\theta+\delta\theta)\|\leq L_z\|\delta\theta\|^\gamma.$$
\end{assumption}
\cref{ass:pm:data_accuracy} is satisfied with $\gamma=2$ if $z$ is twice continuously differentiable (by Taylor's theorem), or if it is locally Lipschitz and semi-algebraic (or, more generally, subanalytic), in which case \cref{ass:pm:data_accuracy} holds for some $\gamma>1$ \cite{Bolte2007}.
If $z$ is locally Lipschitz, the unadapted data $z(\theta)$ satisfy \cref{ass:pm:data_accuracy} with $\gamma=1$, indicating that an adaptation method is therefore only useful if it achieves $\gamma>1$, or if it is exact for small enough $\|\delta\theta\|$.}
\chgo{In \cref{section:borr,section:env}} we provide two examples that verify \cref{ass:pm:data_accuracy}.

We additionally require \cref{eq:pf:finite_horizon_ocp} to be well-behaved around its minimizers, as formalized next.
For simplicity, \chgg{fix a time $t$ and an initial state $x_t$, and omit the dependence on $x_t$ of all quantities defined below;} let $y=\chgg{(x_{\cdot|t},u_{\cdot|t})}$ denote the optimization variable of \cref{eq:pf:finite_horizon_ocp}, let $\chgg{C_\theta(y)}:=\chgg{\sum_{k=0}^{N-1} \ell_\theta(x_{k|t},u_{k|t})+V_\theta(x_{N|t})}$ \chg{be its cost, and let
\begin{align}\label{eq:pm:feasible_set_z}
\mathcal{F}_\theta(z):=\{y\in\mathcal{Y}_\theta: g(\chgg{x_{N|t}},z)\leq 0\},
\end{align}
be its feasible set, where \chgg{$\mathcal{Y}_\theta$} is the set of trajectories satisfying \cref{eq:pf:finite_horizon_ocp:dyn,eq:pf:finite_horizon_ocp:stage} with \chgg{$x_{0|t}=x_t$}.
Further, let $C^*_\theta$ be the optimal value of \cref{eq:pf:finite_horizon_ocp}, define $\mathcal{F}_{\bar\theta}:=\mathcal{F}_{\bar\theta}(z(\bar\theta))$ and $\widehat{\mathcal{F}}_{\bar\theta}:=\mathcal{F}_{\bar\theta}(\hat z)$, where $\hat{z}=z(\theta)+D_\theta z(\theta)[\delta \theta]$, and let $\mathcal{S}_{\bar\theta}$ and $\widehat{\mathcal{S}}_{\bar\theta}$ be the corresponding sets of minimizers.}
\chg{\begin{assumption}\label{ass:pm:quad_growth}
There exist $\epsilon,\kappa,c>0$ such that \cref{eq:pf:finite_horizon_ocp} is feasible for all $\bar\theta=\theta+\delta\theta$ with $\|\delta\theta\|\leq\epsilon$, and
\begin{enumerate}
\item[(a)] $\operatorname*{dist}(y,\mathcal{F}_{\bar\theta}(z))\leq\kappa\|[g(\chgg{x_{N|t}},z)]_+\|$ for all $y\in\mathcal{Y}_{\bar\theta}$ and all $\|z-z(\bar\theta)\|\leq\epsilon$;
\item[(b)] $C_{\bar\theta}(y)\geq C^*_{\bar\theta}+c\operatorname*{dist}(y,\mathcal{S}_{\bar\theta})^2$ for all $y\in\mathcal{F}_{\bar\theta}$.
\end{enumerate}
\end{assumption}
\cref{ass:pm:quad_growth}(a) requires that any dynamically feasible trajectory that does not reach the terminal set is close to one that does, with the distance scaling proportionally with the violation.
This holds in the general case if the Mangasarian--Fromovitz constraint qualification holds for all feasible points \cite[Thm.~2.87]{Bonnans2000}, and it is not needed if $\mathcal{X}^f$ does not depend on $z$.
In the convex case ($f_\theta$ affine, $g$ and $h_\theta$ convex), this holds if the Slater condition holds on the terminal set.
\cref{ass:pm:quad_growth}(b), commonly known as the quadratic growth condition, is standard in sensitivity analysis \cite{Bonnans2000}, and holds trivially when the cost in \cref{eq:pf:finite_horizon_ocp} is strongly convex (although it may hold under considerably weaker conditions).}
\chgg{Since $x_t$ is fixed, the constants in \cref{ass:pm:quad_growth} may depend on $x_t$.
Bounds that hold uniformly over a set of initial states therefore require \cref{ass:pm:quad_growth} to hold uniformly on that set.}

\chg{Under \cref{def:pf:smooth_in_z,ass:pm:data_accuracy,ass:pm:quad_growth} we have the following.}
\begin{theorem}\label{thm:pm:main}
Let \cref{ass:pf:smooth_problem,def:pf:smooth_in_z,ass:pm:data_accuracy,ass:pm:quad_growth} hold, and let $\widehat{C}^*_{\bar\theta}$ be the optimal value of \cref{eq:pf:finite_horizon_ocp} at $\bar\theta$ with $V_{\bar\theta}$ and $\mathcal{X}^f_{\bar\theta}$ replaced by $\widehat{V}_{\bar\theta}$ and $\widehat{\mathcal{X}}^f_{\bar\theta}$.
There exist $\bar\epsilon,L>0$ such that for all $\|\delta\theta\|\leq\bar\epsilon$ and all $\hat y^*\in\widehat{\mathcal{S}}_{\bar\theta}$:
\begin{enumerate}
\item[(i)] $|\widehat{C}^*_{\bar\theta}-C^*_{\bar\theta}|\leq L\|\delta\theta\|^\gamma$;
\item[(ii)] $\operatorname*{dist}(\hat y^*,\mathcal{S}_{\bar\theta})\leq L\|\delta\theta\|^{\gamma/2}$;
\item[(iii)] if $\mathcal{X}^f$ does not depend on $z$, then $\operatorname*{dist}(\hat y^*,\mathcal{S}_{\bar\theta})\leq L\|\delta\theta\|^{\gamma}$.
\end{enumerate}
\end{theorem}
\begin{proof}
Let $\widehat{C}_{\bar\theta}$ be the cost of the adapted problem and $\eta:=\|\hat z-z(\bar\theta)\|$, so that $\eta\leq L_z\|\delta\theta\|^\gamma$ by \cref{ass:pm:data_accuracy}.
Choose $\bar\epsilon$ no larger than the constants $\epsilon$ of \cref{ass:pm:data_accuracy,ass:pm:quad_growth}, and small enough that $\eta\leq\min\{\epsilon,1\}$.
By \cref{ass:pf:smooth_problem}, the sets $\mathcal{Y}_{\bar\theta}$ are contained in a compact convex set $\mathcal{K}$, on which $C_{\bar\theta}$ is Lipschitz with some constant $L_C$ and, by \cref{def:pf:smooth_in_z}, $g$, $V$, and $\nabla_x V$ are Lipschitz in $z$ with some constant $a$.

\emph{(i).}
For all $y\in\mathcal{K}$, $|\widehat{C}_{\bar\theta}(y)-C_{\bar\theta}(y)|=|V(\chgg{x_{N|t}};\hat z)-V(\chgg{x_{N|t}};z(\bar\theta))|\leq a\eta$.
If $y\in\widehat{\mathcal{F}}_{\bar\theta}$, then $g(\chgg{x_{N|t}},\hat z)\leq 0$, so $\|[g(\chgg{x_{N|t}},z(\bar\theta))]_+\|\leq a\eta$ and, by \cref{ass:pm:quad_growth}(a) with $z=z(\bar\theta)$, $\operatorname*{dist}(y,\mathcal{F}_{\bar\theta})\leq\kappa a\eta$.
Symmetrically, using \cref{ass:pm:quad_growth}(a) with $z=\hat z$, $\operatorname*{dist}(y,\widehat{\mathcal{F}}_{\bar\theta})\leq\kappa a\eta$ for all $y\in\mathcal{F}_{\bar\theta}$.
In particular, $\widehat{\mathcal{F}}_{\bar\theta}$ is nonempty and compact, so $\widehat{\mathcal{S}}_{\bar\theta}\neq\emptyset$.

Let $b:=(L_C\kappa+1)a$.
Take $y^*\in\mathcal{S}_{\bar\theta}$ and $y'\in\widehat{\mathcal{F}}_{\bar\theta}$ with $\|y'-y^*\|\leq\kappa a\eta$; then $\widehat{C}^*_{\bar\theta}\leq\widehat{C}_{\bar\theta}(y')\leq C_{\bar\theta}(y')+a\eta\leq C^*_{\bar\theta}+b\eta$.
Conversely, take $\hat y^*\in\widehat{\mathcal{S}}_{\bar\theta}$ and $y''\in\mathcal{F}_{\bar\theta}$ with $\|y''-\hat y^*\|\leq\kappa a\eta$; then $C^*_{\bar\theta}\leq C_{\bar\theta}(y'')\leq C_{\bar\theta}(\hat y^*)+L_C\kappa a\eta\leq\widehat{C}^*_{\bar\theta}+b\eta$, proving (i).

\emph{(ii).}
Following the proof of (i), $C_{\bar\theta}(y'')-C^*_{\bar\theta}\leq\widehat{C}^*_{\bar\theta}+b\eta-C^*_{\bar\theta}\leq 2b\eta$, so \cref{ass:pm:quad_growth}(b) gives $\operatorname*{dist}(y'',\mathcal{S}_{\bar\theta})\leq\sqrt{2b\eta/c}$.
Hence $\operatorname*{dist}(\hat y^*,\mathcal{S}_{\bar\theta})\leq\kappa a\eta+\sqrt{2b\eta/c}\leq(\kappa a+\sqrt{2b/c})\,\eta^{1/2}$, proving (ii).

\emph{(iii).}
If $\mathcal{X}^f$ does not depend on $z$, then $\widehat{\mathcal{F}}_{\bar\theta}=\mathcal{F}_{\bar\theta}$.
Let $p\in\mathcal{S}_{\bar\theta}$ be a closest point to $\hat y^*$ and $\Delta:=\widehat{C}_{\bar\theta}-C_{\bar\theta}$.
Since $\Delta(y)=V(\chgg{x_{N|t}};\hat z)-V(\chgg{x_{N|t}};z(\bar\theta))$ and $\nabla_x V$ is Lipschitz in $z$, $\Delta$ is Lipschitz on $\mathcal{K}$ with constant $a\eta$.
As $p$ is feasible for the adapted problem, $\widehat{C}_{\bar\theta}(\hat y^*)\leq\widehat{C}_{\bar\theta}(p)$, and therefore
$c\|\hat y^*-p\|^2\leq C_{\bar\theta}(\hat y^*)-C_{\bar\theta}(p)=\widehat{C}_{\bar\theta}(\hat y^*)-\widehat{C}_{\bar\theta}(p)-\Delta(\hat y^*)+\Delta(p)\leq a\eta\|\hat y^*-p\|$.
Thus $\operatorname*{dist}(\hat y^*,\mathcal{S}_{\bar\theta})\leq a\eta/c$, which proves (iii).
\end{proof}
\chg{\cref{thm:pm:main} proves that the optimizers of the updated problem using the approximate ingredients remain close to those obtained using exact ingredients, with a difference that scales with the magnitude of $\|\delta \theta\|$.
Observe that \cref{ass:pm:quad_growth}(b) is not needed for (i), and that \cref{ass:pm:quad_growth}(a) is not needed if $\mathcal{X}^f$ does not depend on $z$.}

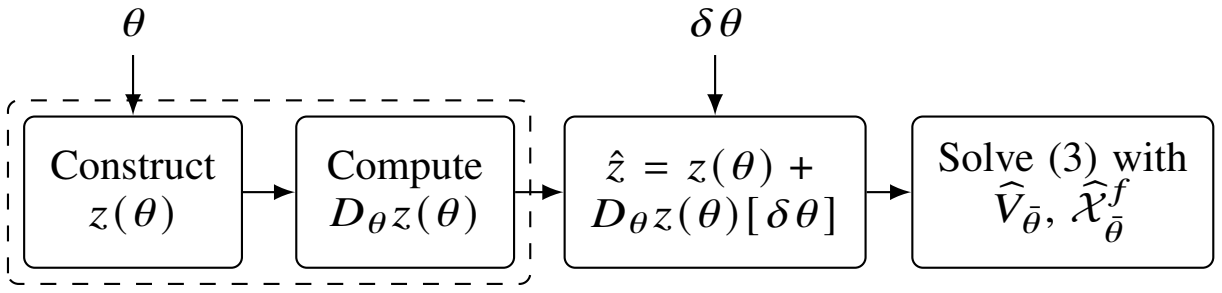
\begin{figure}[t]
\centering
\ifred\colorlet{diagcol}{orange1}\else\colorlet{diagcol}{black}\fi
\begin{tikzpicture}[
    blk/.style={draw=diagcol, text=diagcol, rectangle, rounded corners=2pt, align=center, font=\footnotesize, minimum height=1.0cm, text width=1.55cm, inner sep=2pt},
    arr/.style={->, >=latex, draw=diagcol},
    lbl/.style={text=diagcol, font=\footnotesize}
]
\node[blk, text width=1.3cm] (b1) at (0,0) {Construct\\$z(\theta)$};
\node[blk, text width=1.3cm] (b2) at (1.8,0) {Compute\\$D_\theta z(\theta)$};
\node[blk, text width=1.85cm] (b3) at (3.85,0) {$\hat z = z(\theta)+{}$\\$D_\theta z(\theta)[\delta\theta]$};
\node[blk, text width=1.85cm] (b4) at (6.15,0) {Solve \cref{eq:pf:finite_horizon_ocp} with\\$\widehat{V}_{\bar\theta}$, $\widehat{\mathcal{X}}^f_{\bar\theta}$};
\draw[arr] ($(b1.north)+(0,0.4)$) node[lbl, above] {$\theta$} -- (b1.north);
\draw[arr] ($(b3.north)+(0,0.4)$) node[lbl, above] {$\delta\theta$} -- (b3.north);
\draw[arr] (b1) -- (b2);
\draw[arr] (b2) -- (b3);
\draw[arr] (b3) -- (b4);
\draw[draw=diagcol, dashed, rounded corners=2pt] ($(b1.south west)+(-0.1,-0.1)$) rectangle ($(b2.north east)+(0.1,0.1)$);
% \node[lbl, below] at ($(b1.south)!0.5!(b2.south)+(0,-0.1)$) {\cref{section:borr,section:env}};
\end{tikzpicture}
\caption{\chgo{Overview of the proposed adaptation.}}\label{fig:pm:diagram}
\end{figure}

\chgo{Given terminal ingredients in the form \cref{eq:pf:terminal_ingredients_explicit}, the adaptation only requires the directional derivative $D_\theta z(\theta)[\delta\theta]$, and no additional data or training.
How to compute this derivative depends on how the terminal ingredients are constructed.
In \cref{section:borr,section:env} we address this for two data-driven constructions, and exploit their structure to verify \cref{ass:pm:data_accuracy}.
The resulting procedure is summarized in \cref{fig:pm:diagram}.}

%
% --------------------------------------------------------------------------
%
% 4. LEARNING MPC
\section{\chgt{Adaptation of Learning MPC}}\label{section:borr}
\chgo{We now show how to compute $D_\theta z(\theta)$ for the learning MPC of \cite{Rosolia2017}, which we briefly review here for completeness.
In this construction, the terminal ingredients are built from closed-loop trajectories collected over several iterations, each obtained by solving an MPC problem at every time-step.
This makes it a natural candidate for our method: recomputing the terminal ingredients after a parameter change requires repeating all iterations, whereas their sensitivity can be obtained by differentiating through the MPC problems solved during the construction.}
\chg{Our analysis focuses on both the accuracy of the adapted MPC compared to a re-trained one, and on closed-loop properties (such as recursive feasibility and safety).
We present two adaptation methods: the first is a simple Taylor expansion that follows \cref{eq:pm:terminal_approximated} and fulfills the properties of \cref{thm:pm:main}; the second additionally uses a feedback correction to restore the closed-loop properties of the learning MPC method lost with the Taylor expansion.}

\subsection{Learning MPC}\label{section:borr:lmpc}
Assume that the dynamics in \cref{eq:pf:finite_horizon_ocp} are linear, $x_{t+1}(\theta)=A_\theta x_{t}(\theta)+B_\theta u_{t}(\theta)$, \chg{with $A_\theta$ and $B_\theta$ twice continuously differentiable in $\theta$,} and let $\mathcal{X}_\theta=\mathcal{X}$, $\mathcal{U}_\theta=\mathcal{U}$, and $\ell_\theta(x,u) = x^{\top} Q x + u^{\top} R u$ for some $Q,R \succ 0$ all be independent of $\theta$. 
Assume further that $\mathcal{X}$ and $\mathcal{U}$ are \chg{bounded} polytopes \chg{containing the origin in their interior}.
Let $j\in[0,M]$ denote the iteration index. 
We assume availability of a collection of trajectories $\{ x_{t}^j(\theta),u_{t}^j(\theta) \}_{t\in\N}$, satisfying 
\begin{align}\label{eq:borr:successful_trajectory}
x_{t}^j(\theta) \in \mathcal{X},~ u_{t}^j(\theta)\in \mathcal{U}, ~\forall t\in\N, \text{ and } \lim_{t \to \infty} x_{t}^j(\theta) = 0
\end{align} 
for all $j\in[0,M]$.
\chg{For computational tractability, we truncate each trajectory at a sufficiently large horizon $T$ such that $x_T^j(\theta)$ can be steered to the origin exponentially fast without violating the constraints by the LQR policy $u_t=K_\theta x_t$ at a cost of $x_T^{j,\top}P_{\text{D},\theta} x_T^j$, where $P_{\text{D},\theta}$ and $K_\theta$ are the solution of the discrete-time algebraic Riccati equation and the LQR controller for $(A_\theta,B_\theta,Q,R)$.}
For a given $\theta$, the terminal ingredients at each iteration $j$ are
\begin{subequations}
\label{eq:borr:terminal_ingredients}\begin{align}
&~~~\tilde{\mathcal{X}}_{\theta,j}^{f} := \operatorname*{conv} \bigcup_{i\in[0,j]}\bigcup_{t\in[0,T]} \{ x_t^i(\theta) \},\\
&\begin{aligned}[c]
\tilde{V}_{\theta,j}(x) & := \min_{\lambda \geq 0} ~~ \sum_{i=0}^{j}\sum_{t=0}^{T}\lambda_t^i J_t^i(\theta),\\
& \qquad \text{s.t. } \sum_{i=0}^{j} \sum_{t=0}^{T} \lambda_t^i = 1, ~ \sum_{i=0}^{j} \sum_{t=0}^{T} \lambda_t^i x_t^i(\theta) = x,
\end{aligned} \label{eq:borr:terminal_ingredients:cost}
\end{align}
\end{subequations}
where $J_t^i:=\sum_{\tilde{t}=t}^{T-1}\ell(x_{\tilde{t}}^i(\theta),u_{\tilde{t}}^i(\theta))+\chg{x_T^{i,\top}P_{\text{D},\theta}x_T^i}$ is the cost-to-go of each state $x_t^i(\theta)$, and $\lambda = (\lambda^0,\dots,\chg{\lambda^j})$, with \chg{$\lambda^i=(\lambda^i_0,\dots,\lambda^i_T)$ for each $i$}, collects the barycentric coordinates defining a convex combination of stored states. 
The terminal set $\tilde{\mathcal{X}}_{\theta,j}^f$ is the convex hull of all previously observed states up to iteration $j$, while the terminal cost $\tilde{V}_{\theta,j}$ is obtained via convex interpolation of their corresponding cost-to-go values. 

When these terminal ingredients are used in \cref{eq:pf:finite_horizon_ocp}, recursive feasibility and asymptotic stability of the origin follow from \cite[Theorem 1]{Rosolia2017}. 

For notational convenience, let $X^j(\theta) := [x^j_0(\theta) \, \cdots \, x^j_T(\theta)]$ be the matrix whose $t$-th column coincides with $x_t^j(\theta)$, and let $J^j(\theta) := [J^j_0(\theta)\,\cdots\,J^j_{T}(\theta)]$ be the row vector containing all cost-to-go for iteration $j$. 
Then let $S^j(\theta) := [X^0(\theta)\,\cdots\,X^j(\theta)]$ so that $S^j(\theta) \lambda = \sum_{i=0}^{j} \sum_{t=0}^{T} \lambda_t^i x_t^i(\theta)$ for any $\lambda\in\R^{(T+1)(j+1)}$.
Similarly, let $U^j(\theta) := [u^j_0(\theta)\,\cdots\,u^j_{T-1}(\theta)]$ and $Y^j(\theta) := [U^0(\theta)\,\cdots\,U^j(\theta)]$. 

Since the terminal ingredients at iteration $j$ are fully determined by the collections of states \chg{$S^{j}(\theta)$} and inputs \chg{$Y^{j}(\theta)$}, \chg{as well as $P_{\text{D},\theta}$,} we set \chg{$z^{j}(\theta):=(S^{j}(\theta),Y^{j}(\theta),\theta)$}.
\chgg{Each $J_t^i(\theta)$ depends on $\theta$ only through the stored states and inputs and through $P_{\text{D},\theta}$, so the cost-to-go of all stored states is a function of $z^j(\theta)$, which we denote by $P(z^j(\theta)) := [J^0(\theta)\,\cdots\,J^j(\theta)]$, so that $P(z^j(\theta))\lambda=\sum_{i=0}^{j} \sum_{t=0}^{T} \lambda_t^i J_t^i(\theta)$.}

We can now write \cref{eq:borr:terminal_ingredients} as
\begin{subequations}
\label{eq:borr:terminal_ingredients_alternative}\begin{align}
\mathcal{X}_{j}^f(z^j(\theta)) & = \{ (x,\lambda) : x=S^{j}(\theta)\lambda, \lambda \geq 0, \mathds{1}^{\top}\lambda=1 \}, \\
V_{j}(\lambda;z^j(\theta)) & = P(z^j(\theta)) \lambda.
\end{align}
\end{subequations}
Using \cref{eq:borr:terminal_ingredients_alternative}, the Learning MPC can be formulated as the following QP
\begin{align}\label{eq:borr:mpc}
\begin{split}
\operatorname*{minimize}_{\lambda, \chgg{x_{\cdot|t}, u_{\cdot|t}}} & \quad \chgg{\sum_{k=0}^{N-1} x_{k|t}^{\top}Qx_{k|t} + u_{k|t}^{\top}Ru_{k|t}} + P \lambda,\\
\text{subject to} & \quad \chgg{x_{k+1|t} = A_\theta x_{k|t} + B_\theta u_{k|t}, ~k\in[0,N\!-\!1]}, \\
& \quad \chgg{x_{k|t} \in \mathcal{X},~ u_{k|t} \in \mathcal{U},~ k\in[0,N\!-\!1]}, \\
& \quad \chgg{x_{N|t}} = S \lambda,~ \chgg{x_{0|t}=x_t}, \\
& \quad \mathds{1}^{\top}\lambda = 1, ~ \lambda \geq 0,
\end{split}
\end{align}
where $S=S(\theta)$ and $P=P(z(\theta))$ are determined by the data \chgg{$z(\theta)=(S(\theta),Y(\theta),\theta)$}.
We write \chgg{$\pi(x_t,z(\theta),\theta)$} to indicate the first optimal input of \cref{eq:borr:mpc} with initial state $x_t$ \chgg{and data $z(\theta)$}.

Assuming that an initial trajectory $\{x_t^0(\theta),u_t^0(\theta)\}_{t\in\N}$ satisfying \cref{eq:borr:successful_trajectory} is available, subsequent trajectories $\{x_t^j(\theta),u_t^j(\theta)\}_{t\in\N}$, for $j\in[1,M]$, are generated iteratively using the learning procedure summarized in \cref{alg:borr:learning_mpc_algo}. 
\begin{algorithm}
\caption{Iterative Terminal Ingredients Construction \cite{Rosolia2017}.}\label{alg:borr:learning_mpc_algo}
\begin{algorithmic}[1]
\State \textbf{Require}: $\{ x_t^0(\theta),u_t^0(\theta) \}_{t\in\N}$ satisfying \cref{eq:borr:successful_trajectory}, $T\in\N$.
\State \chg{Form $z^0(\theta)$ from $\{x_t^0(\theta),u_t^0(\theta)\}_{t\in[0,T]}$ and $P_{\text{D},\theta}$.}
\For{$j=1,\dots,M$}
    \State \chg{$x_0^j(\theta)$} $\gets \chgg{x_\text{init}}$, $t\gets 0$.
    \While{$t < T$}
        \State Get optimal input $u_t^j(\theta)=\pi(x_t^j(\theta),z^{j-1}(\theta),\theta)$.
        \State Get next state $x_{t+1}^j(\theta)=A_\theta x_t^j(\theta) + B_\theta u_t^j(\theta)$.
        \State \chg{$t\gets t+1$}
    \EndWhile
    \State Store $\{ x_t^j(\theta),u_t^j(\theta) \}_{t\in[0,T]}$ \chg{and form $z^j(\theta)$}.
\EndFor
\State \textbf{Return} \chg{$z^M(\theta)$.}
\end{algorithmic}
\end{algorithm}

\subsection{First-Order Adaptation}\label{section:borr:taylor}
Consider a parameter change $\bar{\theta}=\theta+\delta \theta$. 
Since the terminal set $\mathcal{X}_{\theta,j}^f$ and cost $V_{\theta,j}(\lambda)$ were constructed with the nominal dynamics, they no longer capture the behavior of the perturbed system. 
In principle, one could discard all data and run \cref{alg:borr:learning_mpc_algo} with the new system. 
However, this is expensive, requiring $M+1$ closed-loop rollouts. 
Instead, we leverage our sensitivity-based framework to approximate how the terminal ingredients change under the parameter perturbation. 
The key idea is to propagate first-order variations of the stored trajectories and to update the terminal set and cost accordingly, without repeating the full learning procedure. 

Let $\delta x_t^j := x_t^j(\bar{\theta})-x_t^j(\theta)$ and $\delta u_t^j := u_t^j(\bar{\theta})-u_t^j(\theta)$ denote the state and input displacements due to the change in dynamics $\delta \theta$.
We now propose a method to recursively compute $D x_t^j(\theta)[\delta \theta] \approx \delta x_t^j$ and $D u_t^j(\theta)[\delta \theta] \approx \delta u_t^j$.
Assuming, for now, that $D x_t^0(\theta)[\delta \theta]$ and $D u_t^0(\theta)[\delta \theta]$ are available, we can compute the directional derivative of $\pi$ to recursively construct, for $j\in[1,M]$ and $t\in[0,T\!-\!1]$,
\begin{subequations}
\label{eq:borr:deviation}\begin{align}
D x_{t+1}^j(\theta)[\delta \theta] & = A_{\theta} D x_t^j (\theta)[\delta \theta] + B_{\theta} D u_t^j (\theta)[\delta \theta] \notag \\ & + \chg{D_\theta A_\theta[\delta\theta]} x_t^j(\theta) + \chg{D_\theta B_\theta[\delta\theta]} u_t^j(\theta), \label{eq:borr:deviation:state} \\
D u_t^j (\theta)[\delta \theta] & = D \pi(x_t^j,z^{j-1},\theta) [D x_t^j(\theta)[\delta \theta], \notag \\ & \quad\, D z^{j-1}(\theta)[\delta \theta], \delta \theta], \label{eq:borr:deviation:input}
\end{align}
\end{subequations}
where $D x_0^j(\theta) = 0$.
In \cref{eq:borr:deviation:input}, we defined $D z^{j-1}(\theta)[\delta \theta]=(D S^{j-1}(\theta)[\delta \theta],D Y^{j-1}(\theta)[\delta \theta], \chg{\delta \theta})$, with $D S^{j-1}(\theta)[\delta \theta] := [D X^0(\theta)[\delta \theta]\,\cdots\,D X^{j-1}(\theta)[\delta \theta]]$, where $D X^i(\theta)[\delta \theta] := [D x_0^i(\theta)[\delta \theta]\,\cdots\,D x_T^i(\theta)[\delta \theta]]$, and $D Y^{j-1}(\theta)[\delta \theta]$ is defined analogously using $D u_t^i(\theta)[\delta \theta]$. 

Since $P(z^{j-1}(\theta))$ is a function of $z^{j-1}(\theta)$, the change in cost-to-go required in \cref{eq:borr:deviation:input} is given by the chain rule $D P(z^{j-1}(\theta))[D z^{j-1}(\theta)[\delta \theta]]$, which can be computed directly from the stored states and inputs and their derivatives.

In \cref{eq:borr:deviation:input}, $D\pi$ is the directional derivative of the solution map of a quadratic program, which can be computed by solving multiple linear system of equations (sharing the same left hand-side), or alternatively a set of quadratic program with few inequality constraints \cite{Jittorntrum1984}.
The problem of differentiating the solution map of optimization problem has a long history dating back to the 60s, which is beyond the scope of this paper.
In our simulations, we rely on \texttt{BP-MPC} framework\footnote{Available at \url{http://github.com/riccardoZuliani98/bpmpc/}.}\,\cite{Zuliani2025} to efficiently evaluate both \cref{eq:borr:deviation:state,eq:borr:deviation:input}.
We stress that this operation is in general significantly cheaper than re-solving the optimization problem needed to construct the value function.

Note that $D x_t^0(\theta)$ and $D u_t^0(\theta)$ can be obtained when, for example, the initial trajectory is generated by a known \chg{(possibly saturated} and possibly $\theta$-dependent) feedback law, \chg{such as} $u_t^0(\theta)=K_\theta x_t^0(\theta)$, by first computing $D u_t^0(\theta)[\delta \theta]$ and then propagating through the linearized dynamics in \cref{eq:borr:deviation:state}.

Applying \cref{eq:pm:terminal_approximated} to \cref{eq:borr:terminal_ingredients_alternative} yields
\begin{subequations}
\label{eq:borr:approximate_terminal}\begin{align}
\widehat{\mathcal{X}}_{\bar\theta,j}^f & = \mathcal{X}_j^f(z^{j}(\theta)+D z^{j}(\theta)[\delta \theta]), \label{eq:borr:approximate_terminal:set} \\  
\widehat{V}_{\bar\theta,j}(\lambda) & = V_j(\lambda; z^{j}(\theta)+D z^{j}(\theta)[\delta \theta]). \label{eq:borr:approximate_terminal:cost}
\end{align}
\end{subequations}
Note that \cref{eq:borr:approximate_terminal:cost} does not approximate the cost-to-go to first order, but evaluates them exactly on the adapted states \chg{$\hat{x}_t^i:=x_t^i(\theta)+D x_t^i(\theta)[\delta \theta]$} and inputs \chg{$\hat{u}_t^i:=u_t^i(\theta)+D u_t^i(\theta)[\delta \theta]$, using $P_{\text{D},\bar\theta}$ to determine the tail of the closed-loop cost}.
The adaptation procedure is summarized in \cref{alg:borr:adaptation}. 
\begin{algorithm}
\caption{First-Order Adaptation of Terminal Ingredients.}\label{alg:borr:adaptation}
\begin{algorithmic}[1]
\State \textbf{Require}: \chg{$z^M(\theta)$ from \cref{alg:borr:learning_mpc_algo} and $\delta\theta$.}
\State \textbf{Require}: $\{D x_t^0(\theta)[\delta\theta],D u_t^0(\theta)[\delta\theta]\}_{t\in[0,T]}$.
\State Form $D z^{0}(\theta)[\delta \theta]:=(D S^{0}(\theta)[\delta \theta],D Y^{0}(\theta)[\delta \theta],\chg{\delta\theta})$.
\For{$j=1,\dots,M$}
    \State $D x_0^j(\theta)[\delta \theta] \gets 0$, $t\gets 0$.
    \While{$t < T$}
        \State Obtain $D u_t^j(\theta)[\delta \theta]$ and $D x_{t+1}^j(\theta)[\delta \theta]$ via \cref{eq:borr:deviation}.
        \State $t\gets t+1$
    \EndWhile
    \State Form $D z^{j}(\theta)[\delta \theta]:=(D S^{j}(\theta)[\delta \theta],D Y^{j}(\theta)[\delta \theta],\delta\theta)$.
\EndFor
\State Construct $\widehat{\mathcal{X}}_{\bar\theta}^f=\widehat{\mathcal{X}}_{\bar\theta,M}^f$ and $\widehat{V}_{\bar\theta}=\widehat{V}_{\bar\theta,M}$ using \cref{eq:borr:approximate_terminal}.
\end{algorithmic}
\end{algorithm}

The adaptation scheme in \cref{alg:borr:adaptation} enjoys the properties of \cref{thm:pm:main} under the following conditions.
\chg{\begin{assumption}\label{ass:LTI_stabilizability}
The dynamics are linear and time-invariant, that is, $f_\theta(x,u)=A_\theta x + B_\theta u$, and $(A_\theta,B_\theta)$ is stabilizable.
\end{assumption}
\begin{assumption}\label{ass:initial_data_smooth}
The initial data $z^0:\theta\mapsto\{ x_t^0(\theta),u_t^0(\theta) \}_{t\in[0,T]}$ is locally Lipschitz and directionally differentiable, with $z^0(\theta+\delta\theta)=z^0(\theta)+Dz^0(\theta)[\delta\theta]+O(\|\delta\theta\|^2)$.
\end{assumption}}
\chg{\cref{ass:initial_data_smooth} holds, for instance, if the initial trajectory is generated by a twice continuously differentiable or a saturated linear feedback, or by solving a quadratic program satisfying LICQ and SSOSC.}
\chg{\begin{assumption}\label{ass:ssosc}
For every $j\in[1,M]$ and $t\in[0,T\!-\!1]$ the problem in \cref{eq:borr:mpc} satisfies the strong second-order sufficient conditions of optimality (SSOSC) and the linear independence constraint qualification (LICQ).
\end{assumption}}
The SSOSC is a mild condition in quadratic programming, and it is verified whenever the problem is strongly convex.
LICQ is a standard requirement in sensitivity analysis \cite{Bonnans2000,Jittorntrum1984}, and it ensures the uniqueness of the dual solution.
\chg{Both properties can be easily verified numerically once the solution of \cref{eq:borr:mpc} is available.}
\chg{Under these conditions, the adapted data are accurate to second order.}
\begin{proposition}\label{prop:borr:sensitivity}
\chg{Under \cref{ass:LTI_stabilizability,ass:initial_data_smooth,ass:ssosc}, \cref{eq:borr:mpc} satisfies \cref{ass:pf:smooth_problem,def:pf:smooth_in_z,ass:pm:quad_growth}, and \cref{ass:pm:data_accuracy} holds with $\gamma=2$.}
\end{proposition}
\begin{proof}
\chg{\cref{ass:pf:smooth_problem} holds since the dynamics are linear with $A_\theta,B_\theta$ twice continuously differentiable, the cost is quadratic, and $\mathcal{X}$, $\mathcal{U}$, and the simplex constraint on $\lambda$ are compact polyhedra. \cref{def:pf:smooth_in_z} holds since the terminal constraint $x=S\lambda$ is bilinear in $(\lambda,S)$, and $P(z)$ is a sum of quadratic functions of the stored states and inputs and of the terms $x_T^{i,\top}P_{\text{D},\theta}x_T^i$, where $P_{\text{D},\theta}$ is twice continuously differentiable in $\theta$ by stabilizability and the implicit function theorem.}
We denote with \chg{$\delta x_t^j$,} $\delta u_t^j$\chg{,} and $\delta z^j$ the true perturbed \chg{states,} inputs\chg{,} and terminal parameter that we wish to approximate with \chg{$D x_t^j$,} $D u_t^j$\chg{,} and $D z^j$, respectively. 
Under SSOSC and LICQ \chg{for the problem with the \chgg{initial state $x_t$} of interest and data $z^M(\theta)$}, the quadratic growth condition holds \chg{locally around the minimizer} by \cite[Theorem 3.150]{Bonnans2000}\chg{, uniformly for small $\|\delta\theta\|$ since SSOSC and LICQ persist under small perturbations of $\theta$ and of the data. Since \cref{eq:borr:mpc} is convex with a bounded feasible set, quadratic growth extends to the whole feasible set, which is \cref{ass:pm:quad_growth}(b). Moreover, LICQ implies the Mangasarian--Fromovitz constraint qualification, which for the convex constraints of \cref{eq:borr:mpc} is equivalent to a Slater condition; by continuity, the latter holds uniformly for small $\|\delta\theta\|$ and $\|z-z^M(\bar\theta)\|$, so that \cref{eq:borr:mpc} remains feasible and \cref{ass:pm:quad_growth}(a) holds as discussed after \cref{ass:pm:quad_growth}.}
\chg{Under SSOSC and LICQ for the problems solved in \cref{alg:borr:learning_mpc_algo}, the KKT system of \cref{eq:borr:mpc} is also strongly regular \cite{Robinson1980}, so the solution map $\pi$ is Lipschitz continuous and directionally differentiable \cite[Theorem 2]{Jittorntrum1984}. Since the data of \cref{eq:borr:mpc} are twice continuously differentiable, \cite{Robinson1980} further gives $\pi(p+\delta p)=\pi(p)+D\pi(p)[\delta p]+O(\|\delta p\|^2)$ for $p=(\chgg{x_t},z,\theta)$, where $D\pi(p)[\cdot]$ is Lipschitz with some constant $L_\pi$.}
\chg{Let $e_t^j:=Dx_t^j-\delta x_t^j$ and $e_z^j:=Dz^j-\delta z^j$, where $e_0^j=0$ and $\|e_z^0\|=O(\|\delta\theta\|^2)$ by the assumption on $z^0$. Since $\delta x_t^j$ and $\delta z^{j-1}$ are $O(\|\delta\theta\|)$ by Lipschitz continuity, the expansion of $\pi$ and \cref{eq:borr:deviation:input} give $\|D u_t^j- \delta u_t^j\|\leq L_\pi(\|e_t^j\|+\|e_z^{j-1}\|)+O(\|\delta\theta\|^2)$, while a Taylor expansion of the dynamics and \cref{eq:borr:deviation:state} give $e_{t+1}^j=A_\theta e_t^j+B_\theta(Du_t^j-\delta u_t^j)+O(\|\delta\theta\|^2)$.}
We can then easily show using induction \chg{over $t$ and $j$} that for $\delta \theta$ sufficiently small, \chg{$\|e_z^j\|\leq L_z\|\delta\theta\|^2$ for all $j\in[0,M]$. This concludes the proof, since $z^M(\theta)+Dz^M(\theta)[\delta\theta]-z^M(\theta+\delta\theta)=e_z^M$.}
%
% We denote with $\delta u(\theta;\delta \theta)$ and $\delta z^j(\theta; \delta \theta)$ the true perturbed inputs and terminal parameter that we wish to approximate with $D u_t^j$ and $D z^j$, respectively. 
% Under SSOSC and LICQ, the quadratic growth condition (and therefore \cref{ass:pm:quad_growth}) holds by \cite[Theorem 3.150]{Bonnans2000}, and the solution map is Lipschitz continuous and directionally differentiable by \cite[Theorem 2]{Jittorntrum1984}. Then $\widehat{V}_{\theta,j}(\lambda)-V_{\theta,j}(\lambda) = (P(z^j+D z^j)-P(z^j)) \lambda$ is Lipschitz with constant $L_P \|D z^j\|$ for some $L_P>0$, since $P(\cdot)$ is quadratic and the stored states and inputs are bounded. 
% Moreover, given any $(x,\lambda)\in \widehat{\mathcal{X}}_{\theta,j}^f$, we have from the definition that $(x+D S^j \lambda,\lambda)\in \mathcal{X}_{\theta,j}^f$, meaning that $(x,\lambda)\in \mathcal{X}_{\theta,j}^f + \|D S^j\| \mathbb{B}$, since $\|\lambda\| \leq 1$. 
% Under \cref{eq:borr:deviation:input} we have by Taylor expansion that $\|D u_t^j- \delta u_t^j(\theta;\delta \theta)\| \leq L_u \|\delta \theta\|^\gamma$ with $\gamma=2$. 
% We can then easily show using induction that for $\delta \theta$ sufficiently small, $\|D R^j\| \leq L_R \|\delta \theta\|^\gamma$ and $\|D S^j\| \leq L_\mathcal{X} \|\delta \theta \|^\gamma$ for all $j\in[0,M]$, concluding the proof.
\end{proof}

\subsection{Feedback-Corrected Adaptation}\label{section:borr:feedback}
The results of \cref{section:pm} rely on a Taylor expansion of the terminal parameters $z(\theta)$ around a nominal value of $\theta$ and can therefore provide accurate estimates for small deviations around the nominal parameter.
\chg{However, the adapted data are not trajectories of the true perturbed system, meaning that the closed-loop properties of \cite{Rosolia2017} do not transfer to the adapted MPC.}
\chg{A natural fix is to apply the adapted inputs $\hat{u}_t^j$ to the perturbed system, but this may lead to an approximation error that propagates through $A_{\bar\theta}$, growing exponentially with $t$.}
\chg{We propose augmenting the adapted input with a feedback correction to eliminate this phenomenon. As our simulations suggest, this technique is capable of handling larger parameter deviations $\delta \theta$ compared to the Taylor adaptation.}

The modification can be applied to any terminal ingredient construction where
\begin{align}\label{eq:extensions:z_trajectory}
\chg{z(\theta) = \{ (x^j(\theta), u^j(\theta)) \}_{j\in [0,M]},}
\end{align}
where $x^j(\theta)=\{ x_t^j(\theta) \}_{t\in[0,T]}$ and $u^j(\theta)=\{ u_t^j(\theta) \}_{t\in[0,T)}$ satisfy $x_{t+1}^j(\theta)=f_\theta(x_t^j(\theta),u_t^j(\theta))$ for all $t\in[0,T)$.

Let $D z(\theta)[\delta \theta]$, $D x_t^j(\theta)[\delta \theta]$, and $D u_t^j(\theta)[\delta \theta]$ denote the Taylor adaptation associated to \cref{eq:extensions:z_trajectory} for the parameter deviation $\delta \theta$. 
Our original algorithm proposes $\hat{z}(\theta)[\delta \theta] = z(\theta)+D z(\theta)[\delta \theta]$ as an approximation to $z(\theta+\delta\theta)$, with $\hat{x}_t^j(\theta)[\delta \theta]=x_t^j(\theta)+D x_t^j(\theta)[\delta \theta]$ and $\hat{u}_t^j(\theta)[\delta \theta]=u_t^j(\theta)+D u_t^j(\theta)[\delta \theta]$.
We propose replacing our original adaptation with
\begin{subequations}
\label{eq:extensions:input_update_full}\begin{align}
\tilde{u}_t^j(\theta)[\delta \theta] & = \chg{\hat{u}_t^j(\theta)[\delta \theta]} \! + \! (\chg{D_x \pi_t^j} \! + \! K_{\theta+\delta\theta}) e_t^j(\theta)[\delta \theta], \label{eq:extensions:input_update_full:input} \\
e_t^j(\theta)[\delta \theta] & = \tilde{x}_t^j(\theta)[\delta \theta] - \chg{\hat{x}_t^j(\theta)[\delta \theta]}, \\
\tilde{x}_{t+1}^j(\theta)[\delta \theta] & = f_{\theta + \delta \theta}(\tilde{x}_t^j(\theta)[\delta \theta],\tilde{u}_t^j(\theta)[\delta \theta]), \label{eq:extensions:input_update_full:state}
\end{align}
\end{subequations}
where \chg{$D_x \pi_t^j=D_x \pi(x_t^j,z^{j-1},\theta)$ (or, if $\pi$ is not differentiable, any element of its generalized Jacobian) and} $K_{\theta+\delta\theta}$ is a feedback controller tuned to ensure that the state deviation $e_t^j(\theta)[\delta \theta]$ does not explode in magnitude.
The term $D_x \pi(x_t^j,z^{j-1},\theta) e_t^j(\theta)[\delta \theta]$ corrects the input to first order for the deviation of $\tilde{x}_t^j(\theta)[\delta \theta]$ from \chg{$\hat{x}_t^j(\theta)[\delta \theta]$}, and can be computed alongside \cref{eq:borr:deviation:input} (for $j=0$, $\pi$ denotes the feedback law generating the first trajectory\chg{, and $D_x\pi:=0$ if this trajectory is computed in open loop}).

To design $K_{\theta+\delta\theta}$, we note that the state deviation obeys, in first approximation and assuming $\tilde{u}_t^j(\theta)[\delta \theta] = \chg{\hat{u}_t^j(\theta)[\delta \theta]}$, the following linear time-varying dynamics
\begin{align}
e_{t+1}^j(\theta)[\delta \theta] & \approx \Phi_t^j(\theta)[\delta \theta] e_t^j(\theta)[\delta \theta] + \phi_t^j(\theta)[\delta \theta], \label{eq:extensions:error_dynamics}
\end{align}
where $\Phi_t^j(\theta)[\delta \theta] = \nabla_x f_{\theta+\delta\theta}(x_t^j(\theta),u_t^j(\theta))$ and 
\begin{align*}
\phi_t^j(\theta)[\delta \theta] & = f_{\theta+\delta \theta}(\chg{\hat{x}_t^j(\theta)[\delta \theta]},\chg{\hat{u}_t^j(\theta)[\delta \theta]}) - \chg{\hat{x}_{t+1}^j(\theta)[\delta \theta]}
\end{align*}
is the one-step error of the Taylor adaptation, which is of order $\|\delta \theta\|^2$.
If the LTV system in \cref{eq:extensions:error_dynamics} is unstable, $e_t^j(\theta)[\delta \theta]$ can rapidly grow with $t$. 
To prevent this phenomenon, $K_{\theta+\delta\theta}$ can be tuned \chg{so that the LTV system with matrices} $\tilde{\Phi}_t^j := \Phi_t^j(\theta)[\delta \theta] + \nabla_u f_{\theta+\delta \theta} (D_x \pi(x_t^j,z^{j-1},\theta) + K_{\theta+\delta\theta})$ \chg{is exponentially stable} for all $j$.
As we demonstrate next, we observed that practically any $K_{\theta+\delta\theta}$ stabilizing $\Phi_0^0(\theta)[\delta \theta] + \nabla_u f_{\theta+\delta \theta} K_{\theta+\delta\theta}$, i.e., disregarding $D_x \pi$, suffices to obtain satisfactory performance.

\chg{Note that \cref{eq:extensions:input_update_full} ensures that the state-input trajectory $\tilde u_t^j(\theta)[\delta \theta]$, $\tilde x_t^j(\theta)[\delta \theta]$ is dynamically feasible, but it does not guarantee that $\tilde u_t^j(\theta)[\delta \theta] \in \mathcal{U}$ or $\tilde x_t^j(\theta)[\delta \theta] \in \mathcal{X}$ for all $t$ and $j$.}
To guarantee recursive feasibility, we can therefore remove any trajectory $\tilde{x}^j(\theta)[\delta \theta]$ (and the associated input trajectory $\tilde{u}^j(\theta)[\delta \theta]$) if $\tilde{x}_t^j(\theta)[\delta \theta] \notin \mathcal{X}$ \chg{or $\tilde{u}_t^j(\theta)[\delta \theta] \notin \mathcal{U}$} for some $t$\chg{, or if $\tilde{x}_T^j(\theta)[\delta \theta]$ is not sufficiently close to the origin}.
While this could in principle lead to the removal of several trajectories, \chg{\cref{prop:borr:acceptance} shows that no trajectory is removed for small enough $\|\delta\theta\|$, and} we observed that this phenomenon occurs rarely in practice and it is to be considered a tradeoff between safety and performance.

\cref{alg:extensions_sim:modified_adaptation} reports a complete overview of the method.

\begin{algorithm}
\caption{\chg{Feedback-Corrected} Adaptation}\label{alg:extensions_sim:modified_adaptation}
\begin{algorithmic}[1]
\State \textbf{Require}: \chg{$z^M(\theta)$ from \cref{alg:borr:learning_mpc_algo} and $\delta\theta$.}
\State Obtain \chg{$\{D x_t^j(\theta)[\delta \theta],D u_t^j(\theta)[\delta \theta]\}$ for $j\in[0,M]$} using \cref{alg:borr:adaptation}.
\State Compute \chg{$K_{\theta+\delta\theta}$} so that $A_{\bar{\theta}} + B_{\bar{\theta}} \chg{K_{\theta+\delta\theta}}$ is stable.
\For{\chg{$j=0,\dots,M$}}
\State \chg{$\tilde{x}_0^j\gets \chgg{x_\text{init}}$, $e_0^j \gets 0$}, $t\gets 0$.
\While{$t < T$}
\State Obtain $\tilde{u}_t^j$ and $\tilde{x}_{t+1}^j$ with \cref{eq:extensions:input_update_full}.
\State \chg{$t\gets t+1$}
\EndWhile
\State \chg{Remove trajectory $j$ if infeasible.}
\EndFor
\State \chg{Form $\tilde{z}^M$ from the remaining trajectories and $\bar\theta$.}
\State \Return \chg{$\widehat{\mathcal{X}}^f_{\bar\theta}=\mathcal{X}^f_M(\tilde{z}^M)$ and $\widehat{V}_{\bar\theta}=V_M(\cdot;\tilde{z}^M)$.}
\end{algorithmic}
\end{algorithm}

\chg{We begin our analysis of \cref{alg:extensions_sim:modified_adaptation} by bounding the error dynamics in \cref{eq:extensions:error_dynamics}, showing that the errors $e_t^j$ are proportional in norm to $\|\delta \theta\|^2$. 
For simplicity, we omit the arguments $\theta$ and $\delta\theta$, and let $L_D>0$ be such that $\|(Dx_t^j,Du_t^j)\|\leq L_D\|\delta\theta\|$ for all $t$ and $j$.
We require the following.}
\chg{\begin{assumption}\label{ass:borr:error_stability}
There exist $c\geq1$ and $\rho\in[0,1)$ such that $\|\tilde{\Phi}_{t-1}^j\cdots\tilde{\Phi}_s^j\|\leq c\rho^{t-s}$ for all $j\in[0,M]$ and $0\leq s\leq t\leq T$.
\end{assumption}}
\chg{If $D_x\pi_t^j$ is disregarded in \cref{eq:extensions:input_update_full:input}, then $\tilde{\Phi}_t^j=A_{\bar\theta}+B_{\bar\theta}K_{\theta+\delta\theta}$, and \cref{ass:borr:error_stability} holds whenever this matrix is Schur stable, which can be achieved by a single feedback gain.
Choosing a time-varying gain can potentially further tame the error propagation at the price of an increased computational complexity, required to generate the control gains.
In our simulations, a single controller sufficed.
Without any feedback, $\|e_t^j\|$ can grow like $\|A_{\bar\theta}\|^t$ if $A_{\bar\theta}$ is unstable.}
\chg{\begin{lemma}\label{lemma:borr:error_bound}
Under \cref{ass:LTI_stabilizability,ass:initial_data_smooth,ass:ssosc,ass:borr:error_stability} there exists some $L_e>0$ independent of $t$ and $j$ for which
$$\|e_t^j\|\leq\frac{c}{1-\rho}\max_{s}\|\phi_s^j\|\leq L_e\|\delta\theta\|^2.$$
\end{lemma}
\begin{proof}
Subtracting $\hat{x}_{t+1}^j$ from \cref{eq:extensions:input_update_full:state} gives $e_{t+1}^j=\tilde{\Phi}_t^j e_t^j+\phi_t^j$ with $e_0^j=0$, and the first bound follows by summing this recursion. Since $\phi_t^j=(A_{\bar\theta}-A_\theta-D_\theta A_\theta[\delta\theta])x_t^j+(B_{\bar\theta}-B_\theta-D_\theta B_\theta[\delta\theta])u_t^j+(A_{\bar\theta}-A_\theta)Dx_t^j+(B_{\bar\theta}-B_\theta)Du_t^j$, Taylor's theorem and $\|(Dx_t^j,Du_t^j)\|\leq L_D\|\delta\theta\|$ give $\|\phi_t^j\|=O(\|\delta\theta\|^2)$.
\end{proof}}
\chg{\Cref{lemma:borr:error_bound} shows that the feedback correction maintains the corrected trajectories $\tilde{x}_t^j$ within $O(\|\delta\theta\|^2)$ of the Taylor-adapted ones $\hat{x}_t^j$, uniformly over the horizon. 
Since $\hat{x}_t^j$ is itself within $O(\|\delta\theta\|)$ of the nominal data, so is $\tilde{x}_t^j$, and the same holds for the inputs.
Our next result proves that if the nominal data satisfy the constraints with some margin, the corrected trajectories remain feasible for small $\delta \theta$.}
\chg{\begin{proposition}\label{prop:borr:acceptance}
Suppose \cref{ass:LTI_stabilizability,ass:initial_data_smooth,ass:ssosc,ass:borr:error_stability} hold.
If $x_t^j(\theta)+\eta\mathbb{B}\subseteq\mathcal{X}$ and $u_t^j(\theta)+\eta\mathbb{B}\subseteq\mathcal{U}$ for some $\eta>0$ and for all $t\in[0,T\!-\!1]$ and $j\in[0,M]$, and if additionally the LQR computed at $\bar\theta$ steers all states in $x_T^j(\theta)+\eta\mathbb{B}$ to the origin without violating the constraints, then there exists some $\bar\epsilon>0$ such that, for all $\|\delta\theta\|\leq\bar\epsilon$, no perturbed trajectory is removed.
\end{proposition}
\begin{proof}
Since $\tilde{x}_t^j=x_t^j(\theta)+Dx_t^j+e_t^j$ and $\tilde{u}_t^j=u_t^j(\theta)+Du_t^j+(D_x\pi_t^j+K_{\theta+\delta\theta})e_t^j$, \cref{lemma:borr:error_bound} gives $\|\tilde{x}_t^j-x_t^j(\theta)\|\leq L_D\|\delta\theta\|+L_e\|\delta\theta\|^2$ and $\|\tilde{u}_t^j-u_t^j(\theta)\|\leq L_D\|\delta\theta\|+\bar{K}L_e\|\delta\theta\|^2$, where $\bar{K}$ bounds $\|D_x\pi_t^j+K_{\theta+\delta\theta}\|$, which is finite since $\pi$ is Lipschitz. Both are smaller than $\eta$ for $\|\delta\theta\|$ small enough, so the constraints hold and the LQR controller computed at $\bar\theta$ steers $\tilde{x}_T^j$ to the origin without violating them.
\end{proof}}
\chg{The feasibility assumption in \cref{prop:borr:acceptance} requires the nominal data used to construct the value function to satisfy all stage constraints strictly.
While this is strong in general, it can be fulfilled by replacing $\mathcal{X}$ and $\mathcal{U}$ in \cref{eq:borr:mpc} with $\mathcal{X}\ominus\eta\mathbb{B}$ and $\mathcal{U}\ominus\eta\mathbb{B}$, respectively, and generating the initial trajectory accordingly.
This may lead to increased conservativeness, but it will not hinder the theoretical properties derived from \cite{Rosolia2017}, which only require feasibility and stability of the recorded trajectories.
Without the tightening, one can show that constraints that are inactive along the nominal data remain satisfied, while active ones are violated by at most $O(\|\delta\theta\|^2)$.}

\chg{Our next result shows that for small perturbations the feedback adaptation restores the closed-loop properties lost with the Taylor correction.
Moreover, the closed-loop cost degrades proportionally with $\|\delta \theta\|^2$.
For simplicity, let $\tilde{z}^M$ and $\tilde{J}_t^j$ denote the feedback-corrected data and cost-to-go, and let $\bar J_t^j$ be the cost-to-go obtained by running \cref{alg:borr:learning_mpc_algo} at $\bar\theta$.
Let $J^{\text{cl}}(\chgg{x_\text{init}})$ be the closed-loop cost attained by running \cref{eq:borr:mpc} at $\bar\theta$ starting from $\chgg{x_\text{init}}$ with data $\tilde{z}^M$.}
\chg{\begin{corollary}\label{cor:borr:feedback}
Under \cref{ass:LTI_stabilizability,ass:initial_data_smooth,ass:ssosc,ass:borr:error_stability}, for all $\|\delta\theta\|$ small enough, $\tilde{z}^M$ satisfies \cref{ass:pm:data_accuracy} with $\gamma=2$ and \cref{thm:pm:main} applies.
If, in addition, the assumptions of \cref{prop:borr:acceptance} hold, then the guarantees of \cite[Theorem 1]{Rosolia2017} hold for the perturbed system with data $\tilde{z}^M$, and there exists $C>0$ such that $J^{\text{cl}}(\chgg{x_\text{init}})\leq\tilde{J}_0^M\leq \bar J_0^M+C\|\delta\theta\|^2$.
\end{corollary}
\begin{proof}
We have $\|\tilde{x}_t^j-x_t^j(\bar\theta)\|\leq\|e_t^j\|+\|\hat{x}_t^j-x_t^j(\bar\theta)\|$ and $\|\tilde{u}_t^j-u_t^j(\bar\theta)\|\leq\bar{K}\|e_t^j\|+\|\hat{u}_t^j-u_t^j(\bar\theta)\|$, which are of order $\|\delta\theta\|^2$ by \cref{lemma:borr:error_bound,prop:borr:sensitivity}.
Under the assumptions of \cref{prop:borr:acceptance}, the corrected data are trajectories of the perturbed system satisfying \cref{eq:borr:successful_trajectory}, so \cite[Theorem 1]{Rosolia2017} applies.
In particular, $J^{\text{cl}}(\chgg{x_\text{init}})\leq\tilde{J}_0^M$ since $\chgg{x_\text{init}}=\tilde{x}_0^M$ is a stored state. 
Since $J_0^M$ is a smooth function of the data, the bounds above give $|\tilde{J}_0^M-\bar J_0^M|\leq C\|\delta\theta\|^2$.
\end{proof}}

%
% --------------------------------------------------------------------------
%
% 5. STOCHASTIC VALUE FUNCTIONS
\section{\chgt{Adaptation of Stochastic Value Functions}}\label{section:env}
\chgo{We now consider the stochastic value function approximation of \cite{Darivianakis2017}, designed for long-horizon economic problems such as seasonal energy storage.
Here the parameter only affects the cost and the data $z(\theta)$ are optimal values of linear programs.
Recomputing the value function therefore requires solving $2M(T+1)$ linear programs, whereas our adaptation reduces to a single inner product.}

\subsection{Stochastic Value Function Approximation}
Consider the following stochastic linear program
\begin{align}\label{eq:env:problem}
\begin{split}
\operatorname*{minimize}_{\substack{\{ u_t,p_t \}_{t\in[0,T]} \\ \{ x_t \}_{t\in[0,T]}}} & \quad \sum_{t=0}^{T} c_{\theta,t}^{\top} p_t \\
\text{subject to}~~ & \quad x_{t+1} = Ax_t + Bu_t + C\xi_t,~ t\in[0,T\!-\!1], \\
& \quad Ex_t+Fu_t+G\xi_t \leq h, ~ t\in[0,T], \\
& \quad H_p p_t + H_u u_t + H_d d_t = 0, ~ t\in[0,T], \\
& \quad w_t = (\xi_t,d_t), ~ t \in[0,T], \\
& \quad x_0 = \chgg{x_\text{init}},
\end{split}
\end{align}
where $T\in\N$ is a large time horizon, $w=(w_0,\dots,w_T)$ is a random unknown disturbance, $p_t$ and $u_t$ are control inputs, $x_t$ is the state of the system, and $c_{\theta,t}$ is the cost at each timestep.
 
\chg{To construct the value function, we solve \cref{eq:env:problem} $M$ times, each time for a known disturbance trajectory $w^j = (w_0^j, w_1^j, \dots, w_{T-1}^j)$ and initial state \chgg{$x_\text{init}^j$}, $j \in [1,M]$. 
This yields $M$ optimal trajectories $\{x^j, p^j\}_{j\in[1,M]}$, whose average we denote by $\bar{x}_t = \frac{1}{M} \sum_{j=1}^{M} x_t^j$}.

Following \cite{Darivianakis2017}, we use the time-varying ingredients\footnote{In \cite{Darivianakis2017} the terminal set and terminal cost affect a subset of the states in $x_t^j$. This can easily be accommodated in our formulation and we therefore omit it for simplicity.}%
\begin{subequations}
\label{eq:env:terminal_ingredients}\begin{align}
\mathcal{X}_{\theta,t}^f & := \{ x :  \munderbar{\alpha} \bar{x}_t \leq x \leq \bar{\alpha} \bar{x}_t \}, \\
V_{\theta,t}(\chgg{x}) & := (1-\lambda_t(\chgg{x}))\, \munderbar{J}_t + \lambda_t(\chgg{x})\, \bar{J}_t, \\
\lambda_t(\chgg{x}) & {}:= \frac{\bar{x}_t^\top (\chgg{x}-\munderbar{\alpha}\bar{x}_t)}{(\bar{\alpha}-\munderbar{\alpha})\|\bar{x}_t\|^2},
\end{align}
\end{subequations}
where $\munderbar{\alpha}>0$ and $\bar{\alpha}>0$ \chg{are the largest and the smallest scalar, respectively,} ensuring $x^j_t\in \mathcal{X}_{\theta,t}^f$ for all $j\in[1,M]$ and $t\in[0,T]$, $\munderbar{J}_t = 1/M \sum_{j=1}^{M} \munderbar{J}_t^j$, and $\munderbar{J}_t^j$ is the optimal cost of \cref{eq:env:problem} restricted to the interval $[t,T]$, with $w=w^j$ and initial condition $x_t=\munderbar{\alpha}\bar{x}_t$ \chg{(which we assume to be feasible)}. We denote by $\munderbar{p}_t^j=(\munderbar{p}_{t,t}^j,\dots,\munderbar{p}_{t,T}^j)$ the corresponding optimal solution, and define $\bar{J}_t$, $\bar{J}_t^j$ and $\bar{p}_t^j$ analogously with $x_t=\bar{\alpha}\bar{x}_t$. 
\chg{We further assume $\bar{\alpha}>\munderbar{\alpha}$ and set $\lambda_t(\chgg{x}):=0$ whenever $\bar{x}_t=0$.}
Note that the terminal cost is given here as the convex interpolation of the average cost-to-go values at the extreme points $\munderbar{\alpha}\bar{x}_t$ and $\bar{\alpha}\bar{x}_t$ of $\mathcal{X}_{\theta,t}^f$.
We can now approximate the solution of \cref{eq:env:problem} for an unknown $w$ by using the receding horizon control law \cref{eq:pf:closed_loop_dynamics}, where \chgg{$\pi_t(x_t)$} is the first optimal control input of
\begin{align}\label{eq:env:mpc}
\begin{split}
& \operatorname*{minimize}_{\chgg{u_{\cdot|t},p_{\cdot|t},x_{\cdot|t}}} \quad \chgg{\sum_{k=0}^{N-1} c_{\theta,t+k}^{\top} p_{k|t}} +V_{\theta,t+N}(\chgg{x_{N|t}}) \\
& \text{s.t.} \quad \chgg{x_{k+1|t} = Ax_{k|t} + Bu_{k|t} + C \bar{\xi}_{t+k},~ k\in[0,N-1]}, \\
& \hphantom{\text{s.t.} } \quad \chgg{Ex_{k|t}+Fu_{k|t}+G \bar{\xi}_{t+k} \leq h, ~ k\in[0,N-1]}, \\
& \hphantom{\text{s.t.} } \quad \chgg{H_p p_{k|t} + H_u u_{k|t} + H_d \bar{d}_{t+k} = 0, ~ k\in[0,N-1]}, \\
& \hphantom{\text{s.t.} } \quad \chgg{x_{0|t} = x_t},~ \chgg{x_{N|t}}\in \mathcal{X}_{\theta,t+N}^f.
\end{split}
\end{align}
where \chgg{$p_{\cdot|t}=(p_{0|t},\dots,p_{N-1|t})$,} $N$ is much smaller than $T$, $\bar{\xi}_t = 1/M \sum_{j=1}^{M} \xi_t^j$ and $\bar{d}_t = 1/M \sum_{j=1}^{M} d_t^j$. 
While in principle we could reuse the adaptation in \cref{eq:borr:terminal_ingredients_alternative}, we propose a method only adapting the terminal cost\chg{: we keep the extreme points $\munderbar{\alpha}\bar{x}_t$ and $\bar{\alpha}\bar{x}_t$ fixed at their nominal values,} disregarding the dependency of $x_t^j$ on $\theta$\chg{, so that $\mathcal{X}_{\theta,t}^f$ and $\lambda_t$ do not depend on $\theta$}. We therefore let $z(\theta):=\{ \munderbar{J}_t^j,\bar{J}_t^j \}_{t\in[0,T],j\in[1,M]}$ and define
\begin{align}
\widehat{V}_{\bar{\theta},t}(\chgg{x}) & = V_{t}(\chgg{x};z(\theta)+Dz(\theta)[\delta \theta]) \notag \\ 
& = V_{\theta,t}(\chgg{x}) + (1-\lambda_t(\chgg{x}))\, D \munderbar{J}_t (\theta)[\delta \theta] \notag \\ & \quad~ +~\lambda_t(\chgg{x})\, D \bar{J}_t (\theta)[\delta \theta], \label{eq:env:value_function_approx}
\end{align}
where $D \munderbar{J}_t (\theta)[\delta \theta] = 1/M \sum_{j=1}^{M} D \munderbar{J}^j_t (\theta)[\delta \theta]$, and
\begin{align}\label{eq:env:dif_diff_approximated}
D \munderbar{J}^j_t (\theta)[\delta \theta] = \sum_{k=t}^{T} (\munderbar{p}^j_{t,k})^\top (c_{\theta+\delta \theta,k}-c_{\theta,k}),
\end{align}
and analogously for $D \bar{J}_t (\theta)[\delta \theta]$.
Note that implementing \cref{eq:env:dif_diff_approximated} can be done at a fraction of the computational cost of \cref{eq:borr:approximate_terminal}, as it only requires the computation of an inner-product between the optimal solutions $\munderbar{p}^j_t$, $\bar{p}^j_t$ and the change in cost. 
\chg{We analyze the accuracy of this adaptation in \cref{sec:env:theory}.}
The complete method is summarized in \cref{alg:env:value_function_adaptation}. 

\begin{algorithm}
\caption{Stochastic Value Function Adaptation.}
\label{alg:env:value_function_adaptation}
\begin{algorithmic}[1]
\State \textbf{Require} $\{ \munderbar{J}^j_t,\bar{J}^j_t,\munderbar{p}^j_t,\bar{p}^j_t \}_{t\in[0,T],j\in[1,M]}$.
\State \textbf{Require} \chg{$\{c_{\theta+\delta\theta,t}-c_{\theta,t}\}_{t\in[0,T]}$}.
\For{\chg{$t\in[0,T]$}}
\State Compute $D \munderbar{J}_t^j(\theta)[\delta \theta]$ and $D \bar{J}_t^j(\theta)[\delta \theta]$ via \cref{eq:env:dif_diff_approximated}.
\State \chg{Average over $j$ to obtain $D \munderbar{J}_t(\theta)[\delta \theta]$ and $D \bar{J}_t(\theta)[\delta \theta]$.}
\State Construct \chg{$\widehat{V}_{\bar{\theta},t}$} using \cref{eq:env:value_function_approx}.
\EndFor
\State \textbf{Return} $\widehat{V}_{\bar{\theta},t}$ for $t\in[0,T]$.
\end{algorithmic}
\end{algorithm}

{\ifred\color{red1}\fi\subsection{Theoretical Guarantees}\label{sec:env:theory}
The approximation error analysis for \cref{eq:env:dif_diff_approximated} relies on the fact that the adapted value function differs from the exact one only through the cost.
Similarly, the optimal costs $\munderbar{J}^j_t$ and $\bar{J}^j_t$ are optimal values of a set of linear programs sharing the same feasible set and only differing in cost.
Due to the linear nature of \cref{eq:env:mpc}, the results in \cref{thm:pm:main} can be strengthened.
We start by studying the accuracy of the value function approximation in \cref{eq:env:dif_diff_approximated}.
We define $\delta c_k := c_{\theta+\delta\theta,k}-c_{\theta,k}$ and $\delta c_{[t,T]} := (\delta c_t,\dots,\delta c_T)$.
For simplicity, we take the cost as parameter, so that $\theta:=(c_0,\dots,c_T)$.

Our results require the following assumption.
\begin{assumption}\label{ass:env:labels}
For all $j\in[1,M]$ and $t\in[0,T]$, the linear programs whose optimal value is $\munderbar{J}^j_t$ and $\bar{J}^j_t$ have a nonempty feasible set that is bounded in the $(p_t,\dots,p_T)$ coordinates.
\end{assumption}
We use $D>0$ to denote the maximum diameter of the feasible set projected onto the $p$ coordinates.
For simplicity, we use $\munderbar{J}^j_t(\theta)$ and $\munderbar{J}^j_t(\bar\theta)$ to denote the exact optimal values computed with the nominal and perturbed cost parameters, respectively, and denote the values adapted with \cref{eq:env:dif_diff_approximated} as $\widehat{\munderbar{J}}{}^j_t := \munderbar{J}^j_t(\theta) + D\munderbar{J}^j_t(\theta)[\delta\theta]$.
We use an analogous notation for $\bar{J}^j_t$.
\begin{proposition}[Accuracy of the adapted labels]\label{proposition:env:adaptation}
Under \cref{ass:env:labels}, for all $j\in[1,M]$, $t\in[0,T]$, and $\delta\theta$:
\begin{enumerate}[label=(\roman*)]
\item $0\leq \widehat{\munderbar{J}}{}^j_t-\munderbar{J}^j_t(\bar\theta)\leq D\|\delta c_{[t,T]}\|$; in particular the adapted data $z(\theta)+Dz(\theta)[\delta\theta]$ satisfy \cref{ass:pm:data_accuracy} with $\gamma=1$;
\item if the problem whose optimal value is $\munderbar{J}^j_t(\theta)$ has a unique solution, there exists $\varepsilon>0$ such that $\widehat{\munderbar{J}}{}^j_t=\munderbar{J}^j_t(\bar\theta)$ for all $\|\delta c_{[t,T]}\|\leq \varepsilon$; in particular, if this holds for all $j$ and $t$, the adapted data satisfy \cref{ass:pm:data_accuracy} for any $\gamma\in\N_{>0}$.
\end{enumerate}
The same holds for $\bar{J}^j_t$.
\end{proposition}
\begin{proof}
Let $\mathcal{P}$ be the projected feasible set of the problem defining $\munderbar{J}^j_t$, which is a nonempty polytope by \cref{ass:env:labels}, and let $J(c):=\min_{p\in\mathcal{P}}c^\top p$. With $c:=(c_{\theta,t},\dots,c_{\theta,T})$, $\delta:=\delta c_{[t,T]}$, and $p^*:=\munderbar{p}^j_t$, we have $\munderbar{J}^j_t(\theta)=J(c)$, $\munderbar{J}^j_t(\bar\theta)=J(c+\delta)$, and, by \cref{eq:env:dif_diff_approximated}, $\widehat{\munderbar{J}}{}^j_t=J(c)+(p^*)^\top\delta=(c+\delta)^\top p^*$.
 
(i) Since $p^*\in\mathcal{P}$, we have $J(c+\delta)\leq(c+\delta)^\top p^*=\widehat{\munderbar{J}}{}^j_t$, which is the lower bound. For the upper bound, let $q$ be a minimizer of $(c+\delta)^\top p$ over $\mathcal{P}$. Since $p^*$ minimizes $c^\top p$, we have $c^\top(p^*-q)\leq0$, and therefore $\widehat{\munderbar{J}}{}^j_t-J(c+\delta)=c^\top(p^*-q)+\delta^\top(p^*-q)\leq\|\delta\|\|p^*-q\|\leq D\|\delta\|$.
 
(ii) If $p^*$ is the unique minimizer, it is a vertex of $\mathcal{P}$, and every other vertex $v$ satisfies $c^\top v\geq J(c)+g$ for some gap $g>0$. Let $r:=g/D$. If $\|\delta\|\leq r$, then $(c+\delta)^\top(v-p^*)\geq g-\|\delta\|\|v-p^*\|\geq0$ for every such $v$. Since a linear function attains its minimum over a polytope at a vertex, $p^*$ minimizes $(c+\delta)^\top p$ over $\mathcal{P}$, i.e., $J(c+\delta)=(c+\delta)^\top p^*=\widehat{\munderbar{J}}{}^j_t$.

The claims on \cref{ass:pm:data_accuracy} follow from the bounds above, since $z$ collects finitely many labels and $\|\delta c_{[t,T]}\|\leq\|\delta\theta\|$.
\end{proof}
\cref{proposition:env:adaptation} shows that the error is zero for small perturbation under the assumption that the LP used to generate the data have a unique solution, and scales linearly with the perturbation otherwise (due to the piecewise linear nature of the value function).

We now translate accuracy in the values $\munderbar{J}_t^j$ and $\bar{J}_t^j$ into accuracy in the solution of the optimization problem.
Let
\[
V_{\bar\theta,t}(x):=(1-\lambda_t(x))\,\munderbar{J}_t(\bar\theta)+\lambda_t(x)\,\bar{J}_t(\bar\theta)
\]
be the exact terminal cost using the recomputed values at $\bar{\theta}$.
Additionally, let $\widehat{\mathcal{S}}_{\bar\theta}$ and $\mathcal{S}_{\bar\theta}$ be the sets of optimizers of \cref{eq:env:mpc} at $\bar\theta$ with terminal cost $\widehat{V}_{\bar\theta,t+N}$ and $V_{\bar\theta,t+N}$, respectively.
\begin{proposition}[Accuracy of the adapted MPC]\label{proposition:env:mpc_accuracy}
Let \cref{ass:env:labels} hold and let \cref{eq:env:mpc} be feasible at $\theta$. Then:
\begin{enumerate}[label=(\roman*)]
\item if the optimizers $\munderbar{p}^j_t$ and $\bar{p}^j_t$ are unique for all $j$ and $t$, there exists \chg{$\bar{r}>0$, independent of $t$ and \chgg{$x_t$},} such that $\widehat{\mathcal{S}}_{\bar{\theta}}=\mathcal{S}_{\bar{\theta}}$ for all $\|\delta\theta\|\leq\bar{r}$;
\item \chg{$0\leq\widehat{C}^*_{\bar\theta}-C^*_{\bar\theta}\leq D\|\delta\theta\|$ for all $\delta\theta$, where $\widehat{C}^*_{\bar\theta}$ and $C^*_{\bar\theta}$ are the optimal values corresponding to $\widehat{\mathcal{S}}_{\bar{\theta}}$ and $\mathcal{S}_{\bar{\theta}}$.}
\end{enumerate}
\end{proposition}
\begin{proof}
\chg{Since the feasible set of \cref{eq:env:mpc} does not depend on $\theta$, the two MPC problems share the same feasible set and stage cost, and only differ in the terminal cost.} Note that $\|\delta c_{[t,T]}\|\leq\|\delta\theta\|$ for all $t$.

(i) Apply \cref{proposition:env:adaptation}(ii) to all labels and let $\bar{r}$ be the smallest of the finitely many radii $r$. Then $z(\theta)+Dz(\theta)[\delta\theta]=z(\bar\theta)$ whenever $\|\delta\theta\|\leq\bar{r}$, so the adapted and fixed-node terminal costs coincide, and so do the two MPC problems.

(ii) \chg{Since $\mathcal{X}^f_{\theta,t}$ contains the stored states and $\bar\alpha>\munderbar{\alpha}$, we have $\bar{x}_t\geq0$, and hence $\lambda_t(x)\in[0,1]$ for all $x\in\mathcal{X}^f_{\theta,t}$. Therefore, $\widehat{V}_{\bar\theta,t}(x)-V_{\bar\theta,t}(x)$ is a convex combination of $\widehat{\munderbar{J}}_t-\munderbar{J}_t(\bar\theta)$ and $\widehat{\bar{J}}_t-\bar{J}_t(\bar\theta)$, each of which is an average of terms in $[0,D\|\delta\theta\|]$ by \cref{proposition:env:adaptation}(i). As every feasible point of \cref{eq:env:mpc} satisfies $\chgg{x_{N|t}}\in\mathcal{X}^f_{\theta,t+N}$, the costs of the two MPC problems differ by at most $D\|\delta\theta\|$ on the common feasible set, the adapted one being never smaller, and the claim follows by taking the infimum.}
\end{proof}
\cref{proposition:env:mpc_accuracy} reveals that, assuming a unique solution, the adaptation is exact locally and it grows linearly otherwise, mirroring \cref{proposition:env:adaptation}.
The uniqueness requirement (which is generic for linear programs and can be verified a posteriori) only concerns the labels.

Our last result quantifies the closed-loop implications of \cref{proposition:env:mpc_accuracy}.
Let $\pi_t(\chgg{x_t})$ and $\widehat{\pi}_t(\chgg{x_t})$ be the optimal inputs of \cref{eq:env:mpc} at $\bar\theta$ with terminal costs $V_{\bar\theta,t+N}$ and $\widehat{V}_{\bar\theta,t+N}$, respectively.
\begin{corollary}[Closed-loop behavior]\label{corollary:env:closed_loop}
Under \cref{ass:env:labels}, if the optimizers $\munderbar{p}^j_t$ and $\bar{p}^j_t$ are unique for all $j$ and $t$, there exists $\bar{r}>0$ such that the closed-loop trajectories generated by $\widehat{\pi}_t$ and $\pi_t$ coincide for every initial condition and every realization of the disturbance for all $\|\delta\theta\|\leq\bar{r}$.
\end{corollary}
\begin{proof}
The radius in \cref{proposition:env:mpc_accuracy}(i) does not depend on $t$ or \chgg{$x_t$}, so $\widehat{\pi}_t=\pi_t$ for all $t$.
\end{proof}}
%
% In our application, the boundedness requirement always holds, since $p_k$ is determined by $u_k$ and $d_k$ through the energy balance and $u_k$ is bounded; feasibility holds if the extreme points $\munderbar{\alpha}\bar{x}_t$ and $\bar{\alpha}\bar{x}_t$ are admissible initial conditions.

%
% --------------------------------------------------------------------------
%
% 6. NUMERICAL RESULTS
\section{\chgt{Numerical Results}}\label{section:num}
\chgo{We now validate the adaptation schemes numerically.}

\subsection{\chgt{Learning MPC}}\label{section:borr:simulations}

\chg{We test our adaptation techniques on two experiments: first, we deploy the Taylor-based scheme on a two-dimensional example; then, we consider a more challenging four-dimensional Monte Carlo experiment where we compare both the Taylor-based and the feedback-corrected alternatives.
In both experiments, we include a quadratic penalization of $\lambda$ in \cref{eq:borr:mpc} to ensure strong convexity of the objective, and hence the SSOSC}.\footnote{Unlike \cite{Rosolia2017}, we move the terminal state cost $\chgg{x_{N|t}^{\top} Q x_{N|t}}$ from the value function to the objective of \cref{eq:borr:mpc} and replace each $J_t^i$ with $J_t^i - x_t^{i,\top} Q x_t^i$, so that the cost of $x_N$ is evaluated exactly rather than interpolated. The resulting terminal cost coincides with \cref{eq:borr:terminal_ingredients:cost} at the stored states and is smaller in the interior of $\tilde{\mathcal{X}}_{\theta,j}^f$, while still upper bounding the optimal cost-to-go. Moreover, the quadratic penalization of the terminal state is required for strong convexity. One can verify that the guarantees of \cite[Theorem 1]{Rosolia2017} are preserved\chg{, except that the penalization of $\lambda$ yields practical rather than asymptotic stability}.}

\subsubsection{\chgt{Two-Dimensional Example}}
We deploy our method on the LTI system $x_{t+1}=A_\theta x_t + B_\theta u_t$, with $\chgg{x_\text{init}}= (-3.95, -1)$ and
\[
A_\theta = \begin{bmatrix}
1&1-\theta_1 \\ -\theta_2 & 1+\theta_3
\end{bmatrix},~ B_\theta = \begin{bmatrix}
0 \\ 1-\theta_4
\end{bmatrix}.
\]
We impose the constraints $x_t \in \mathcal{X}=\{ x : \|x\|_\infty \leq 6 \}$ and $u_t\in \mathcal{U}:=\{ u: |u| \leq 1\}$ and choose the cost $Q=\operatorname*{diag}(1,10)$, $R=1$\chg{, with a $10^{-6}$ quadratic penalization of $\lambda$}. 
Here, we choose $\theta=0$ as nominal parameter and use a single $\bar{\theta}=\rho \tilde{\theta}$, where $\tilde{\theta}$ is sampled randomly from \chg{$\Theta := [0.3,0.7] \times [0.02,0.05] \times [0.12,0.15] \times [0.2,0.6]$} and $\rho=1.2$ \chg{is a scalar controlling the magnitude of the perturbation}. 
We choose a total horizon of $T=100$ and a prediction horizon of $N=4$, and run $M=2$ iterations to construct the terminal ingredients. 
We use a minimum energy control input to generate the first trajectory, obtained by solving a quadratic program.

\begin{figure}[b]
\centering
\ifcompile
    \input{Figures/convex_hull/convex_hull.tex}\\[-0.6em]
\else
    \includegraphics{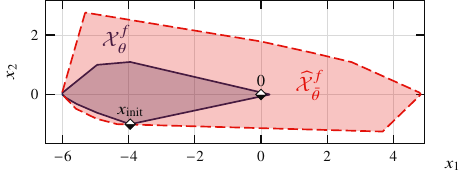}\\[-0.6em]
\fi
\caption{Nominal (blue) and adapted (red) terminal sets.}\label{fig:borr:convex_hull}
\end{figure}

\begin{figure}
\centering
\ifcompile
    \input{Figures/heatmap/heatmap.tex}\\[-1em]
\else
    \includegraphics{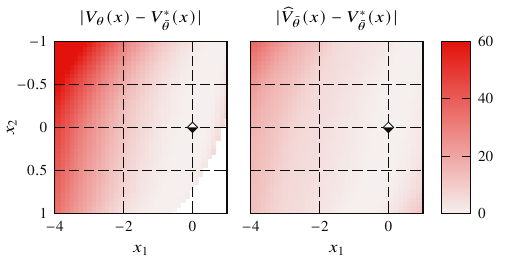}\\[-1em]
\fi
\caption{Absolute value function error (computed with respect to true value function $V^*_{\bar{\theta}}$) of nominal value function $V_\theta$ and adapted value function $\widehat{V}_{\bar{\theta}}$.}\label{fig:borr:value}
\end{figure}

\cref{fig:borr:value} shows the difference (in absolute value) between the exact value function (obtained as the optimal value of an MPC with a long prediction horizon $N=200$ and terminal state fixed at the origin) and the approximation obtained through \cref{eq:borr:terminal_ingredients:cost} with our adaptation strategy (on the right) and without (on the left) on a grid of $40 \times 40$ initial states from the interval $[-4,1] \times [-1,1]$. 
The non-adapted scheme is using the perturbed dynamics $\bar{\theta}$ with the \chg{nominal} terminal ingredients $P$ and $S$ \chg{(computed with $\theta$)}. 
Observe how the error is much closer to $0$ if the value function is adapted. 
At the same time, the adaptation modifies the terminal set as shown in \cref{fig:borr:convex_hull}. 

\begin{figure}
\centering
\ifcompile
    \input{Figures/heatmap/heatmap_input.tex}\\[-1em]
\else
    \includegraphics{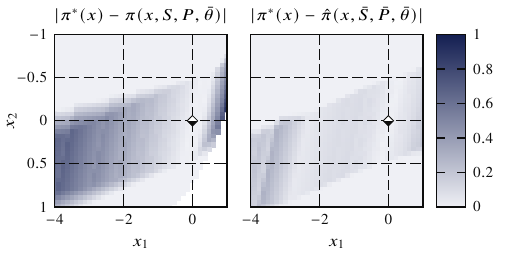}\\[-1em]
\fi
\caption{Absolute input error (computed with respect to optimal input $\pi^*_{\bar{\theta}}$) with and without update of terminal ingredients.}\label{fig:borr:input}
\end{figure}

In \cref{fig:borr:input} we report the absolute difference between the optimal input and the input obtained with adaptation (right) and without (left). 
Once again, observe how the adaptation greatly reduces the error. 
Note further that the unadapted MPC problem is not feasible for all states in the grid (the white squares). 
This is to be expected, since only states that belong to the $N$-steps backward reachable set of the safe set can be successfully regulated to the origin and, because of the initial condition located at $(-3.95,-1)$, the states in the bottom right corner of the grid don't satisfy this property. 
However, the adapted MPC is feasible for all states in the grid\chg{, although, as discussed in \cref{section:borr:feedback}, the Taylor adaptation does not preserve the closed-loop properties of \cite{Rosolia2017}}.

\subsubsection{\chgt{Monte Carlo Study}}

\chg{We now compare the Taylor-based adaptation of \cref{section:borr:taylor} with the feedback-corrected adaptation of \cref{section:borr:feedback} for growing values of $\|\delta \theta\|$.}

We consider a four-dimensional integrator with sampling time $0.1$, and generate $100$ perturbed systems $\tilde{\theta}$ by randomly sampling continuous-time systems with poles in the interval $(0.25,0.75)$ and discretizing them with the same sampling time.
Next, we scale the perturbation by a factor of $\rho \in \{ 0.25,0.5,0.75,1,1.1,1.2,1.3 \}$.
We impose the constraints $x_t \in \mathcal{X}=\{ x : \|x\|_\infty \leq 3 \}$ and $u_t\in \mathcal{U}:=\{ u: |u| \leq 2\}$, and choose $Q=10I$ and $R=1$ as cost, with a $10^{-5}$ quadratic penalization of $\lambda$.
We set $T=200$, $N=10$, and run $M=4$ iterations to construct the terminal ingredients. 
The initial policy is a saturated LQR controller with weights $(Q,20R)$, and the feedback adaptation in \cref{alg:extensions_sim:modified_adaptation} is another LQR computed at $(A_{\bar{\theta}},B_{\bar{\theta}})$ with weights $(Q,100R)$.
% \chg{\todo{Specify whether $D_x\pi_t^j$ is used in \cref{eq:extensions:input_update_full:input}, and how many trajectories are removed by \cref{alg:extensions_sim:modified_adaptation}.}}

\begin{figure}
\centering
\ifcompile
\input{Figures/monte_carlo/monte_carlo_double.tex}\\[-1em]
\else
\includegraphics{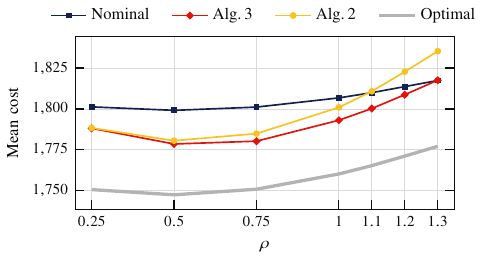}\\[-1em]
\fi
\caption{Average cost (lines) for various control algorithms over $\rho$.}
\label{fig:extensions_sim:monte_carlo}
\end{figure}

As shown in \cref{fig:extensions_sim:monte_carlo}, using \cref{alg:extensions_sim:modified_adaptation} leads to a scheme that maintains better performance for larger values of uncertainty (red line) compared to the original scheme obtained with \cref{alg:borr:adaptation} (orange line).
\chgo{For the largest values of $\rho$, the nominal terminal ingredients (blue line) outperform \cref{alg:borr:adaptation} and match \cref{alg:extensions_sim:modified_adaptation}.
Note that these values of $\rho$ correspond to large perturbations of the nominal system, for which the first-order approximation is no longer accurate, and which are not covered by \cref{thm:pm:main}.}
% \chg{For small perturbations, both adaptations improve on the nominal terminal ingredients (blue line), whereas for larger values of $\rho$ the Taylor adaptation performs worse than the nominal one.
% Since both adaptations are accurate to second order by \cref{prop:borr:sensitivity,cor:borr:feedback}, this gap is likely due to the fact that only the feedback-corrected data are trajectories of the perturbed system.}
The optimal cost (gray line) is the optimal value of an MPC with a long prediction horizon $N=200$ and terminal state fixed at the origin.
The initial condition is fixed to the condition used for training $(-2.5,0,0,0)$.
% In addition, observe how the number of problems where the modified scheme maintains feasibility is consistently larger compared to the original scheme (columns in the background). 
% Observe also how \cref{alg:extensions_sim:modified_adaptation} maintains feasibility on a larger number of examples when the initial condition is not randomized (as expected).

\subsection{\chgt{Energy Dispatch}}\label{section:env:simulations}

\subsubsection{Problem Setting}
We now test our algorithm on a synthetic energy-dispatch problem by simulating an energy hub over an annual horizon of $T=365$ days with a daily sampling period.
We generate three exogenous signals: electricity and gas prices $\chgg{c_t} \in \mathbb{R}^2$, electricity and heat demands $\chgg{d_t} \in \mathbb{R}^2$, and photovoltaic (PV) production $\chgg{\xi_t} \in \mathbb{R}$. 
Heat demand is strongly winter-peaking, while electricity demand has a milder seasonal profile with a small summer increase.
The gas price is positively correlated with heat demand and has a winter premium.
Electricity prices increase with load and gas price, and decrease with PV availability.
All exogenous signals are reported in \cref{fig:dispatch} and in our code.
The state $\chgg{x_t} \in \mathbb{R}^2$ collects the storage levels of the short-term (battery) and long-term devices.
The input $\chgg{u_t} \in \mathbb{R}^2$ represents the corresponding charging and discharging actions, with $\chgg{u_{t,i}}<0$ denoting charging. 
The storage dynamics are linear,
\[
\chgg{x_{t+1} = A x_t + B u_t + C \xi_t},
\]
where $A=\operatorname*{diag}(0.97,0.9995)$ and $B=\operatorname*{diag}(-0.95,-0.4)$, indicating a daily self-discharge (i.e., loss in the storage) of $3\%$ for the battery and $0.05\%$ for the seasonal storage, and conversion factors between bus energy and storage energy of $0.95$ and $0.4$, respectively.
Since the same factors apply to charging and discharging, storage losses are only due to self-discharge.
We set $C = 0$ indicating that PV production enters through the energy balance.
The hub covers its aggregated demand with grid purchases of either carrier, PV production, and storage.
The energy balance imposes
\[
\chgg{p_{t,1} + p_{t,2} + v_t + u_{t,1} + u_{t,2} = d_{t,1} + d_{t,2}},
\]
where \chg{$\chgg{p_{t,1}}$ and $\chgg{p_{t,2}}$ are the electricity and gas purchases, respectively, and} $\chgg{v_t\in[0,\xi_t]}$ is the PV energy used, which we treat as an additional input, assuming that any surplus is curtailed.
We impose operating limits $0 \leq \chgg{x_t} \leq x_{\max} := (50,7000) \,\text{MWh}$, $|\chgg{u_t}| \leq u_{\max} := (40,200)\,\text{MWh/day}$ and $\chgg{p_t} \geq 0$.

\subsubsection{Simulation Results}
\begin{figure}
\centering
\includegraphics{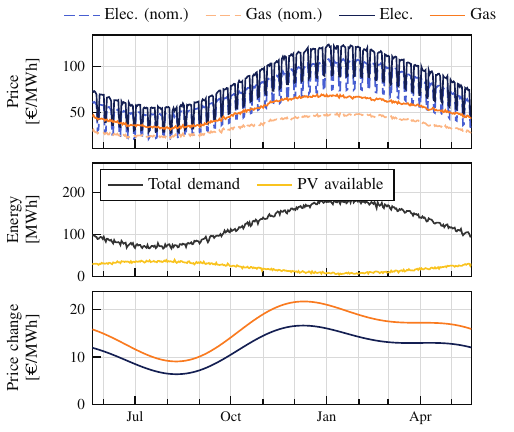}
\caption{Prices (top), demands (center), and PV energy (bottom) across a year. The top pane reports both nominal (dashed) and perturbed (solid) prices.}\label{fig:dispatch}
\end{figure}

We construct the value function with $M=10$ training samples, a prediction horizon of $N=3$, and set $\chgg{x_\text{init}}=(0,0)$, reflecting a realistic annual operating cycle in which the seasonal storage starts the year empty and it is expected to be fully discharged by the end of the year.
The terminal constraint affects only the seasonal storage.
For simplicity, all controllers use the real demand and PV production within their prediction horizon.
We then perturb the prices to capture the effect of rising inflation and policy driven adjustments in energy costs.
Specifically, electricity and gas prices increase on average by $12$ and $16$ euros per MWh, respectively, with a seasonal component that makes the increase larger in winter.
The cost perturbation is shown in the top plot of \cref{fig:dispatch}.

We test four different controllers: i) \textit{MPC Nominal} uses the nominal terminal ingredients and the updated prices, providing a fair and easy-to-obtain baseline, ii) \emph{MPC ET} uses our adaptation method (\cref{alg:env:value_function_adaptation}) to update the terminal value function (but not the terminal set) in addition to using the updated prices, iii) \emph{MPC Retrained} recomputes the terminal value function using data generated under the perturbed price profile but keeps the same terminal constraint, and iv) \emph{Optimal} solves the full-horizon linear program with perfect foreknowledge of the future prices, demands, and photovoltaic production, representing a lower bound on the attainable cost.

The numerical results, reported in \cref{table:dispatch_results}, reveal three key insights.
First, deploying the nominal controller on the perturbed scenario leads to a clear performance degradation ($10.8\%$) compared to the optimal.
Second, the proposed method recovers most of the loss, with just a $0.3\%$ suboptimality gap at almost no computational cost (only $3.3\,\text{ms}$ to compute the update).
Third, the fully retrained controller reduces the suboptimality to just $0.1\%$, but this comes at great computational cost ($74\,\text{s}$).
% Note however that this controller does not beat our proposed approach, highlighting that although the retrained controller approaches the optimal benchmark, its data-driven construction does not guarantee optimality.
% \chg{Moreover, since \emph{MPC Retrained} also recomputes the extreme points of the terminal set, it is not covered by \cref{corollary:env:adaptation}, which compares our method with a retraining that keeps them fixed.}

\begin{table}
\centering
% Yearly cost and computational time of the controllers of 4_run_energy_dispatch.py, read from
% eh_dispatch_scalars.dat (yearly costs) and eh_timings.dat (wall times).
% "Update" is the time needed to obtain the terminal ingredients for the perturbed prices,
% "Solve" the mean time of one LP solved online.
{
\ifmainfile
\pgfplotsset{table/search path={Figures/energy_dispatch}}
\fi

\pgfplotstableread{eh_dispatch_scalars.dat}\ehscalars
\pgfplotstableread{eh_timings.dat}\ehtimings

% \ehfpu{expr}: evaluate expr with the fpu (the costs exceed the range of pgfmath), result in \ehres
\newcommand\ehfpu[1]{%
    \pgfkeys{/pgf/fpu=true, /pgf/fpu/output format=fixed}%
    \pgfmathparse{#1}\global\let\ehres\pgfmathresult
    \pgfkeys{/pgf/fpu=false}}

% \ehcost{c}, \ehgap{c}: yearly cost [k€] of controller c and its gap to the clairvoyant LP [%]
\newcommand\ehcost[1]{%
    \pgfplotstablegetelem{0}{#1_total}\of\ehscalars
    \ehfpu{\pgfplotsretval/1000}%
    \num[round-mode=places, round-precision=1]{\ehres}}
\newcommand\ehgap[1]{%
    \pgfplotstablegetelem{0}{#1_total}\of\ehscalars\let\ehJ\pgfplotsretval
    \pgfplotstablegetelem{0}{clairvoyant_total}\of\ehscalars
    \ehfpu{100*(\ehJ/\pgfplotsretval - 1)}%
    \num[round-mode=places, round-precision=1]{\ehres}}

% \ehtime{stage}{case}{column}: entry of eh_timings.dat in the row (stage, case), to 2 figures
\newcommand\ehtime[3]{%
    \def\ehkey{#1/#2}%
    \pgfplotstablegetrowsof\ehtimings
    \pgfmathtruncatemacro\ehlast{\pgfplotsretval - 1}%
    \pgfplotsforeachungrouped\ehrow in {0,...,\ehlast}{%
        \pgfplotstablegetelem{\ehrow}{stage}\of\ehtimings\let\ehstage\pgfplotsretval
        \pgfplotstablegetelem{\ehrow}{case}\of\ehtimings
        \edef\ehthis{\ehstage/\pgfplotsretval}%
        \ifdefstrequal{\ehthis}{\ehkey}{\pgfplotstablegetelem{\ehrow}{#3}\of\ehtimings\let\ehval\pgfplotsretval}{}}%
    \num[round-mode=figures, round-precision=2]{\ehval}}

\begin{tabular}{lcccc}
\toprule
& \textbf{Cost} [k\texteuro] & \textbf{Gap} [\%] & \textbf{Update} [s] & \textbf{Solve} [ms] \\
\midrule
\emph{MPC Nominal}   & \ehcost{not_adapted} & \ehgap{not_adapted} & --                              & \ehtime{closed-loop}{not-adapted}{meanms} \\
\emph{MPC ET (ours)}        & \ehcost{adapted}     & \ehgap{adapted}     & \ehtime{adaptation}{nom}{totalsec} & \ehtime{closed-loop}{adapted}{meanms} \\
\emph{MPC Retrained} & \ehcost{retrained}   & \ehgap{retrained}   & \ehtime{learning}{opt}{totalsec}   & \ehtime{closed-loop}{retrained}{meanms} \\
\emph{Optimal}       & \ehcost{clairvoyant} & --                  & --                              & \ehtime{clairvoyant}{year}{meanms} \\
\bottomrule
\end{tabular}
}

\caption{Cost (in thousands of euros), percentage suboptimality compared to \textit{Optimal}, and computation times for each method. ``Update'' is the computational burden required for the retraining / adaptation, ``Solve'' indicates the average solve time per problem instance.}\label{table:dispatch_results}
\end{table}
%
% --------------------------------------------------------------------------
%
% 7. CONCLUSION
\section{Conclusion}
We proposed a principled way to adapt the terminal ingredients (cost and set) of an MPC controller, allowing for rapid recomputation whenever system parameters change.
We showcased our method on two different value function approximation schemes.

\chgo{The main limitation of our approach is that its guarantees are local, as they rely on a first-order expansion around the nominal parameter.
For larger parameter changes, our adaptation can serve as the predictor in a predictor--corrector continuation scheme along a path from the nominal to the perturbed parameter, where the feedback correction of \cref{section:borr:feedback} acts as a corrector that maps the predicted data back to trajectories of the system.
Future work will focus on characterizing the step size that preserves the guarantees of \cref{thm:pm:main} along the path, and on designing correctors for other constructions, such as warm-started linear programs for the stochastic value functions of \cref{section:env}.}

%
% ==========================================================================
% BIBLIOGRAPHY
% ==========================================================================
%
\bibliographystyle{IEEEtran}
\ifbio
\else
\balance
\fi
\bibliography{Sources/ref.bib}
%
% ==========================================================================
% BIOGRAPHY
% ==========================================================================
\end{document}